\documentclass[trackchanges, twocolumn]{aastex701}

\usepackage{gensymb}
\usepackage{subcaption}
\usepackage{booktabs} 
\journalinfo{Accepted for publication in The Astrophysical Journal Letters}
\begin{document}

\title{The Search for the Planet Predicted by a Velocity Kink in the HD 97048 Protoplanetary Disk}

\author[0009-0007-3210-4356]{Camryn Mullin}
\affiliation{Department of Physics and Astronomy, University of Victoria, Victoria, BC, V8P 5C2, Canada}
\email[show]{camrynmullin@uvic.ca}  

\author[0000-0001-9290-7846]{Ruobing Dong}
\affiliation{Kavli Institute for Astronomy and Astrophysics, Peking University, Beijing 100871, China}
\affiliation{Department of Physics and Astronomy, University of Victoria, Victoria, BC, V8P 5C2, Canada}
\email[show]{rbdong@pku.edu.cn}

\author[orcid=0000-0002-0834-6140,gname=Jarron, sname='Leisenring']{Jarron Leisenring}
\affiliation{Steward Observatory, Department of Astronomy, The University of Arizona, Tucson, AZ 85721, USA}
\email{jarronl@arizona.edu}

\author[0000-0002-6773-459X]{Doug Johnstone}
\affiliation{NRC Herzberg Astronomy and Astrophysics, 5071 West Saanich Rd, Victoria, BC V9E 2E7, Canada}
\affiliation{Department of Physics and Astronomy, University of Victoria, Victoria, BC, V8P 5C2, Canada}
\email{Douglas.Johnstone@nrc-cnrc.gc.ca}

\author[0000-0001-7255-3251]{Gabriele Cugno}
\affiliation{Department of Astrophysics, University of Z\"urich, Winterthurerstrasse 190, 8057 Z\"urich, Switzerland}
\affiliation{Department of Astronomy, University of Michigan, Ann Arbor, MI 48109, USA}
\email{gabriele.cugno@uzh.ch}

\author[orcid=0000-0002-6964-8732, gname=Kellen, sname='Lawson']{Kellen Lawson}
\affiliation{Space Telescope Science Institute, 3700 San Martin Dr, Baltimore, MD 21218, USA}
\email{klawson@stsci.edu}

\author[orcid=0000-0002-1511-310X,gname=Yu-Chia, sname='Lin']{Yu-Chia Lin}
\affiliation{Steward Observatory, Department of Astronomy, The University of Arizona, Tucson, AZ 85721, USA}
\affiliation{Department of Physics, University of Arizona, USA}
\email{yuchialin@arizona.edu}

\author[0000-0001-6341-310X]{Miles Lucas}
\affiliation{Steward Observatory, Department of Astronomy, The University of Arizona, Tucson, AZ 85721, USA}
\email{mileslucas@arizona.edu}

\author[0000-0002-4309-6343]{Kevin Wagner}
\affiliation{Steward Observatory, Department of Astronomy, The University of Arizona, Tucson, AZ 85721, USA}
\email{kevinwagner@arizona.edu}

\author[orcid=0000-0002-9977-8255,gname=Schuyler, sname='Wolff']{Schuyler G. Wolff}
\affiliation{Steward Observatory, Department of Astronomy, The University of Arizona, Tucson, AZ 85721, USA}
\email{sgwolff@arizona.edu}

\author[0000-0003-1227-3084]{Michael R. Meyer}
\affiliation{Department of Astronomy, University of Michigan, Ann Arbor, MI 48109, USA}
\email{mrmeyer@umich.edu}

\author[0000-0002-7893-6170]{Marcia Rieke}
\affiliation{Steward Observatory, Department of Astronomy, The University of Arizona, Tucson, AZ 85721, USA}
\email{mrieke@arizona.edu}


\begin{abstract}
Localized kinks in protoplanetary disk gas kinematics offer a promising indirect route to discovering newborn planets, yet independent confirmation of these candidates remains elusive. We present the latest targeted direct-imaging test of the kink-planet paradigm using JWST/NIRCam observations of HD 97048, a benchmark system wherein a $2$--$3\,M_{\rm Jup}$ planet has been predicted at a projected separation of $0\farcs45$. We perform coronagraphic imaging with the F200W and F444W filters using angular differential imaging (ADI) and reference star differential imaging (RDI). The F200W ADI results reveal a $5.3\sigma$ companion candidate offset by $34^\circ$ in position angle from the predicted planet location, with a clump at the same position in the F200W RDI data, but no corresponding detection in F444W with either method. The F200W flux of $4.5\times10^{-4}$Jy indicates a planet mass of $9.2\,M_{\rm Jup}$ for a 1 Myr planet under AMES-Cond evolutionary models and assuming no local disk extinction. The F444W upper limit is compatible with this photometric interpretation.
Residual ADI systematics and structured scattered light from the disk prevent us from confirming the planetary nature of this source. 
At the outer edge of the scattered-light disk, our F200W data reach a detection limit of $1.7\times10^{-6}$ Jy, corresponding to $0.4\,M_{\rm Jup}$ under the same evolutionary model assumptions.
The RDI analysis further resolves the disk rings in total intensity and reveals azimuth-dependent brightness asymmetries that may trace shadows or intrinsic nonaxisymmetric structure. 

\end{abstract}



\section{Introduction}
\setcounter{footnote}{0}
The gas in a protoplanetary disk is expected to follow a smooth, nearly Keplerian velocity field. The Atacama Large Millimeter/submillimeter Array (ALMA) can trace this motion through spatially and spectrally resolved gas observations. In recent years, several protoplanetary disks have shown localized deviations from smooth rotation, often appearing as ``kinks'' in otherwise continuous velocity-channel emission, including HD~163296, HD~97048, MWC~480, AS 209, several DSHARP disks, and the recent exoALMA sample \citep{Pinte2018, Pinte2019, Pinte2020, Pinte2025, Bae2022, Izquierdo2022, Izquierdo2023, Fedele2023}. 
These velocity kinks reveal local perturbations to the gas flow and may be produced by pressure structures, vortices, or embedded giant planets \citep{Bollati2021, Bae2023}. If planets are responsible for some velocity kinks, disk kinematics would provide a powerful indirect route to detecting young planets that remain inaccessible to direct imaging.

\begin{figure*}[ht]%
    \centering
    \includegraphics[width=\textwidth]{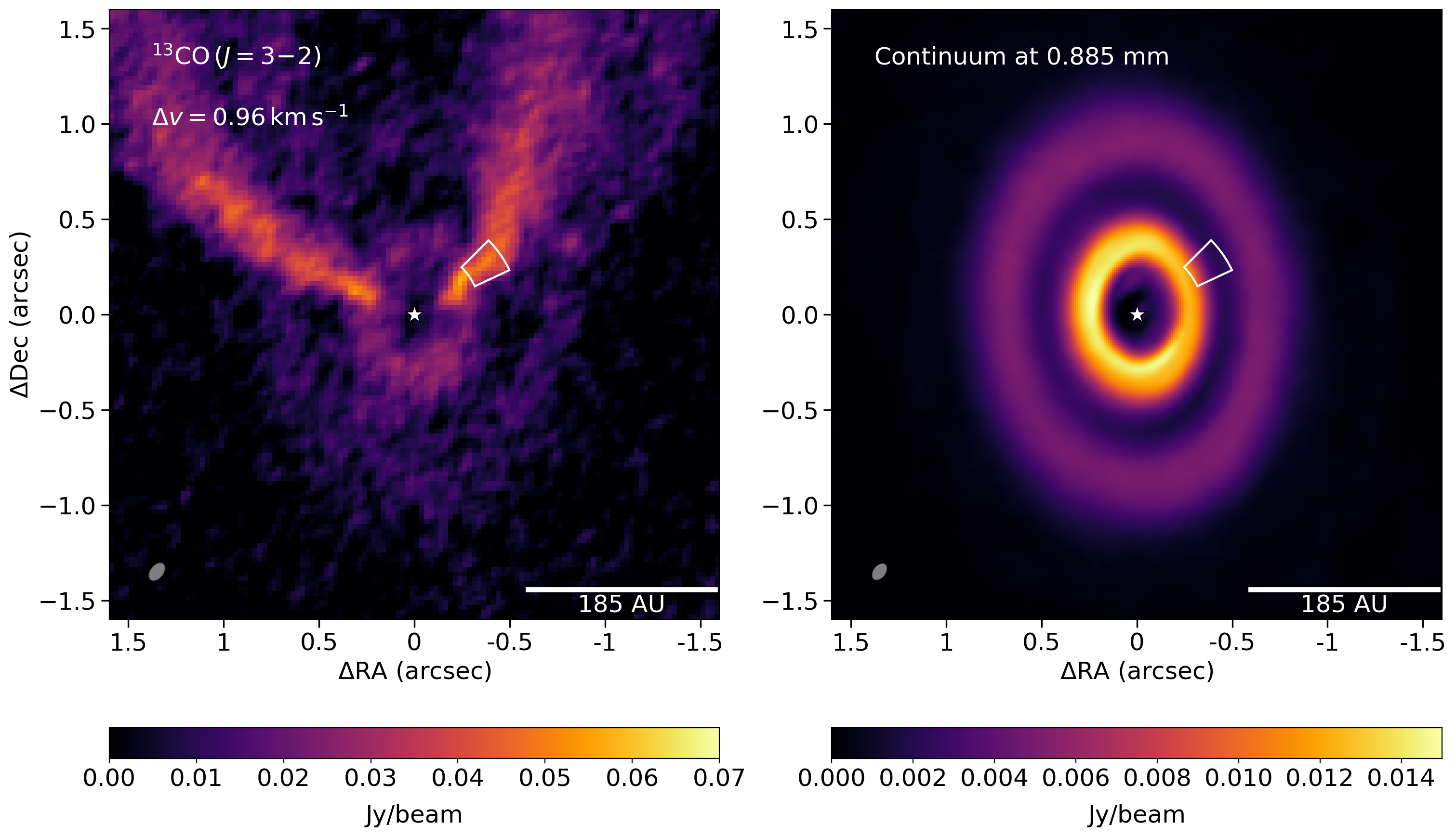}
\caption{ALMA observations of HD~97048 showing a $^{13}$CO $J=3\!-\!2$ velocity-channel map at $\Delta v = 0.96~{\rm km~s^{-1}}$ (\textbf{left}) and the millimeter continuum emission at 0.885 mm (\textbf{right}). 
The synthesized beam is shown in the lower left of each panel. 
The white box marks the predicted location of the planet proposed by \citet{Pinte2019} to drive the velocity kink, at a projected separation of $0\farcs45 \pm 0\farcs1$ and a position angle of $-55^\circ \pm 10^\circ$.}
    \label{fig:ALMA}
\end{figure*}

A decisive test of the kink--planet interpretation is whether the planets predicted from localized gas-kinematic signatures can be recovered independently with high-contrast imaging. So far, only a few such targeted tests have been carried out, and none has produced a confirmed detection. The HD~163296 disk was observed with the James Webb Space Telescope (JWST) Near-Infrared Camera (NIRCam) using coronagraphic high-contrast imaging to search for point-source counterparts at the two predicted velocity-kink locations, but no associated sources were found \citep{Uyama2025}. The AS~209 disk has an ALMA-reported $^{13}$CO circumplanetary disk candidate and associated localized $^{12}$CO velocity perturbations, which motivated follow-up H$\alpha$ imaging with MagAO-X and HST. However, no line emission was detected at the candidate location \citep{Bae2022, Cugno2023}. The Elias~2-24 and WISPIT 2 systems each provide a suggestive but distinct case: in each system a previously reported direct-imaging candidate was later found to be spatially coincident with localized CO kinematic and thermal anomalies, rather than the planets being first predicted from a classical channel-map kink \citep{Pinte2023, Bensity2026, vandermarel2026}. 

Beyond direct imaging, \cite{Speedie2022} tested the planet interpretation by searching ALMA dust-continuum images for the midplane spiral wakes expected to accompany kink-producing planets \citep{Speedie2022spiral}. They found no clear continuum spiral counterpart for most reported velocity-kink candidates and noted that, in several disks with detected spirals, the spiral geometry did not align with wakes launched from the predicted planet locations. 
Thus, no planet predicted from a velocity kink has yet been independently confirmed, leaving the planet interpretation of these kinematic signatures in urgent need of direct observational tests.

Among the kink-planet candidates examined by \cite{Speedie2022}, HD~97048 was the only case where uncertainties in the disk geometry prevented a definitive continuum-based test of the planet interpretation. HD~97048 is a $\sim$3.5~Myr  \citep{Arun2019}, intermediate-mass (2.4~$M_\odot$, \citealt{Pinte2019}) star located at a distance of $184.4\pm0.7$ pc \citep{Gaia2023}. It possesses a protoplanetary disk with multiple rings and gaps which have been resolved in NIR scattered light \citep{Ginski2016} and in millimeter continuum with ALMA \citep{vanderplas2017}. The disk has a PA of $2^\circ.8\pm1^\circ.6$ and inclination of $39^\circ.9 \pm1^\circ.8$ \citep{Ginski2016}. The potential kink planet is located at a PA of $-55\degree\pm10\degree$ and a projected separation of 0\farcs45$\pm$0\farcs1 \citep{Pinte2019}. This lies within a disk gap seen in ALMA continuum, adding to the compelling nature of the candidate. The ALMA observations in CO and mm-continuum are shown in Figure~\ref{fig:ALMA}, with the expected kink planet location marked by the white region annotation. Given the (disk plane) orbital separation of 130 au from the \cite{Pinte2019} disk models, the local Keplerian velocity is 0.37 deg/yr.

In this Letter, we report the results of JWST/NIRCam observations  intended to directly image the HD~97048 kink-planet candidate. 
The manuscript is organized as follows:
\S\ref{sec: observations and data reduction} describes the observations and presents the data reduction and PSF-subtraction methods. \S\ref{sec: results} presents our PSF subtraction results and derives the planet-detection limits in flux, contrast, and mass. \S\ref{sec: discussions} discusses our candidate planet detection, previous constraints on planet mass, and the resolved scattered-light disk. \S\ref{sec: conclusion} summarizes our conclusions.

\section{Observations and PSF Subtraction} \label{sec: observations and data reduction}
In this section we describe our observational setup, data reduction, and PSF subtraction techniques.

\subsection{Observations}\label{sec: observations}
Our observations of HD~97048 were taken on UT 2025 May 13 with JWST/NIRCam in coronagraphic imaging mode using the MASK335R mask under Guaranteed Time Observations (GTO) Program 4543 (PI: J. Leisenring). We acquired simultaneous pairs of short and long wavelength exposures with the F200W and F444W filters\footnote{The F210M and F335M filters were used for the target acquisition sequence.}. Sequential observations at two spacecraft roll angles with $10\degree$ separation were employed to enable angular differential imaging (ADI; \citealt{Marois2006}). We also observed the reference star I~Car at a single roll position to allow for reference star differential imaging (RDI; \citealt{schneider2005}). 

For the F200W and F444W science filters we use the SHALLOW4 readout pattern with 10 groups composing a single 52~s integration. After each integration, the charge on the detector is reset to avoid saturation. Each exposure consisted of thirty integrations, leading to a total exposure time of 1560~s,
or $\sim26$ minutes per roll angle. The reference star (I~Car) also used SHALLOW4 readout pattern, but with eight integrations per 1618~s exposure, and nine total exposures taken at nine different dither positions. 

\begin{figure*}[ht]%
    \centering
    \includegraphics[width=\textwidth]{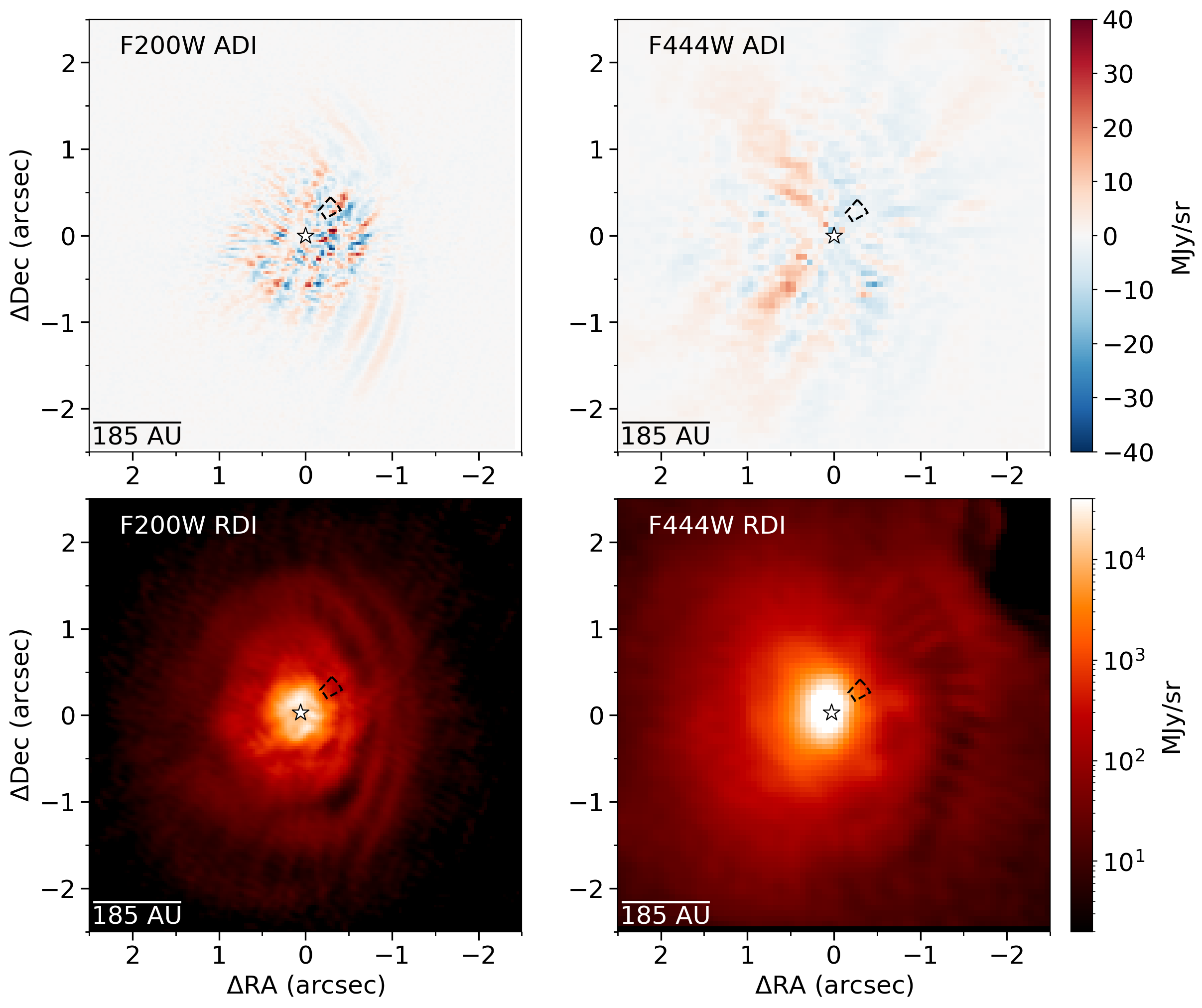}
    \caption{
    JWST/NIRCam PSF subtraction results. The predicted kink-planet location, adjusted for Keplerian rotation, is marked by the black region. All images are north-up, east-left. \textbf{Top:} classical ADI residuals. \textbf{Bottom:} {\tt Winnie} HPF-RDI reductions with deconvolution, corrected for coronagraphic attenuation. F200W has 75 deconvolution iterations, while F444W has 100. 
    The data used to create this figure are available in the online article.
    }
    \label{fig:Reductions}
\end{figure*}

\begin{figure*}[ht]%
    \centering
    \includegraphics[width=\textwidth]{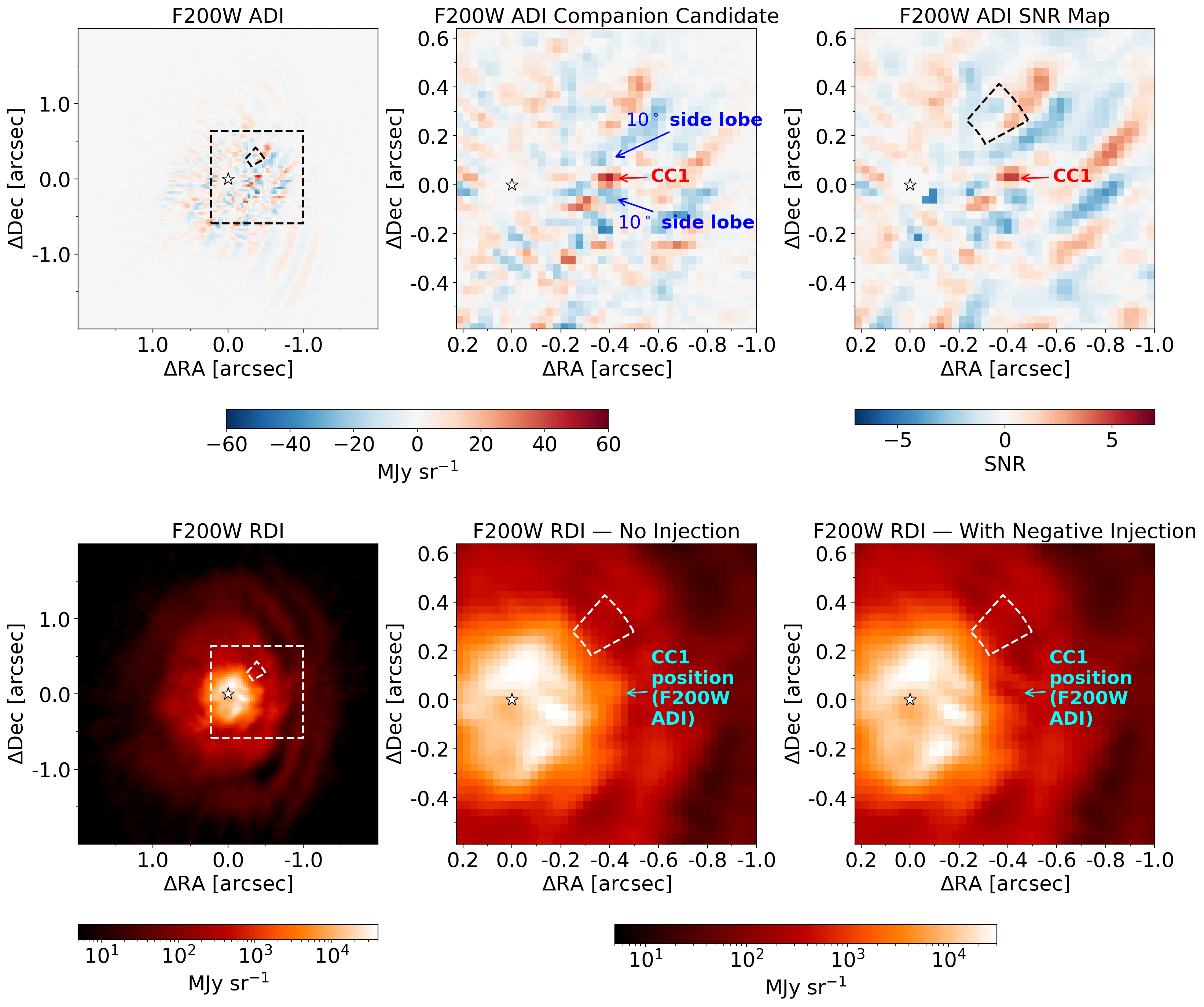}
    \caption{
    F200W ADI and RDI images of the companion candidate CC1. In both rows, the dashed boxes in the left panels mark the regions enlarged in the corresponding middle and right panels. \textbf{Top left:} ADI results from Figure~\ref{fig:Reductions}. Note that the ADI images are not corrected for ADI throughput or coronagraphic transmission. \textbf{Top middle:} close-up of CC1 showing the positive residual and characteristic negative side lobes at position-angle offsets of $\pm10^\circ$.  \textbf{Top right:} SNR map of the same region centered on CC1. \textbf{Bottom left:} RDI results from Figure~\ref{fig:Reductions} corrected for coronagraphic transmission. \textbf{Bottom middle:} close-up showing a clump at CC1's position. \textbf{Bottom right:} the same region after injecting a negative-flux synthetic planet at CC1's position and repeating the RDI reduction, showing removal of the clump seen in the middle panel.}

    \label{fig:CC1}
\end{figure*}

\subsection{Data Reduction} \label{sec: data reduction}
The first stages of data reduction are performed with the {\tt spaceKLIP} pipeline \citep{Kammerer2022, Carter2023}, a version of the {\tt pyKLIP} (\citealt{Wang2015}) data reduction pipeline optimized for space-based JWST observations. We follow the recommended NIRCam reduction workflow described by \citet{Kammerer2022} and \citet{Carter2023}, and the official {\tt spaceKLIP} documentation.
Uncalibrated files are first supplied to {\tt spaceKLIP}, where a slope is fit to each integration ramp to produce {\tt rateints} files. Flux calibration is then applied to generate calibrated {\tt calints} files.

Once the calibrated exposures are obtained, the data are prepared for PSF subtraction through median subtraction to mitigate uncalibrated bias drifts, bad-pixel correction, and image registration. We first replace flagged pixels that are either dead or saturated with valid pixels at the same location from other frames, when available. Pixels without a suitable replacement are instead assigned the median value of their neighboring pixels, followed by the application of an image-plane median filter.

For the F444W data we then apply a sigma-clipping step to identify saturated or dead pixels beyond those already flagged by the JWST pipeline. However, we skip this step for  the F200W data, as we find that this procedure suppresses one of the stellar PSF speckles in the first roll angle, producing an artificial point-source-like residual after PSF subtraction. Omitting this step does not appear to compromise bad-pixel identification, as no obvious bad-pixel residuals remain in the reduced images.

\subsection{Centering}\label{sec:centering}
The standard {\tt spaceKLIP} centering algorithm registers each PSF exposure by matching it to a synthetic, perfectly centered JWST/NIRCam PSF generated with {\tt STPSF} \citep{Perrin2014}. However, we find that this approach produces unsatisfactory alignment for our dataset, with both the science and reference PSFs exhibiting multi-pixel offsets between exposures.

To improve the image registration, we instead use the {\tt find\_pix\_offsets} function available in a development branch of {\tt webbpsf\_ext} \citep{Leisenring_WebbPSF_Extensions_2025}. Unlike the standard {\tt spaceKLIP} centering routine, this algorithm is designed to robustly register images containing extended disk emission by performing a cross correlation algorithm against an oversampled synthetic PSF using finely gridded steps. We generate the reference PSF using an A0V stellar spectrum, adopt an oversampling factor of four, and enable cross-correlation ({\tt xcorr=True}) when determining the image offsets. This procedure substantially improves the alignment.

\subsection{ADI PSF Subtraction}\label{sec:adipsf}
We find that the {\tt spaceKLIP} principal component analysis (PCA) implementation for ADI leaves strong residual PSF speckles, particularly in the F200W data. Because a primary goal of this work is to search for embedded planets, achieving deep detection limits within the disk requires minimizing these residuals. We observe similar behavior with the Vortex Image Processing ({\tt VIP}: \citealt{Gomez2017}) pipeline, both when using PCA and median-subtraction algorithms. We therefore adopt classical ADI, in which the integrations from the two roll angles are median combined, the resulting two images are each subtracted from one another, and the two residual images are subsequently north aligned and median combined. 
The $10\degree$ roll separation corresponds to an angular displacement of 0\farcs08 at the predicted planet separation ($0\farcs45$), equal to the F200W coronagraphic PSF FWHM at this separation. Thus, a point source at the predicted location would retain a measurable positive residual.

\subsection{RDI PSF Subtraction}\label{sec:rdipsf}
We use the {\tt Winnie} pipeline \citep{Lawson2023}, which is optimized for PSF subtraction in systems containing extended disk emission. We followed the work of \cite{Lin2026} with the TW Hya disk. Each step of the reduction process was done to the two roll angles individually, and the final two products were aligned to north and median combined at the end. To prepare the data for {\tt Winnie} RDI, the centered exposures are first co-added across integrations and padded with a 40 pixel border on each side of the image.

Our reference star observed in the same program does not provide an adequate PSF match due to the lack of extended emission from a circumstellar disk, leaving substantial stellar residuals after subtraction. While 
a dedicated reference star observed on the same night reduces temporal variations in the PSF, differences in wavefront errors, pointing, and the presence of extended disk emission in the science target can still limit subtraction performance \citep{Girard2022, Lawson2022}. Instead, a larger PSF library combined with High-Pass-Filter RDI (HPF-RDI) enables the construction of a more representative PSF model \citep{Sanghi2022, Lawson2022}. We therefore compile an extended PSF library from the Mikulski Archive for Space Telescopes (MAST; \citealt{Brasseur2020}). We select observations identified as PSF reference stars, excluding binary systems. 
We additionally require matching filters, coronagraphic observing modes, and subarray configurations. Finally, each candidate observation is visually inspected, and exposures exhibiting contamination or unusually high noise are discarded.

Once the PSF library of 23 stars is assembled, we perform HPF-RDI using {\tt Winnie}. The reference stars and their relative weights are shown in Figure~\ref{fig:star_weights}. HPF-RDI improves the over-subtraction of the stellar PSF near the coronagraph but does not noticeably improve the recovery of disk structure within the PSF region compared with classical RDI, as demonstrated in Figure~\ref{fig:old RDI}. We therefore apply the {\tt Winnie} deconvolution algorithm \citep{Lawson2022} to further suppress the residual PSF and enhance the visibility of the disk rings. The number of deconvolution iterations is chosen to maximize the recovery of disk structure while avoiding excessive noise amplification. We adopt 75 iterations for F200W and 100 iterations for F444W. The effect of varying the number of iterations is shown in  Figure~\ref{fig:Deconv}. The final deconvolved images provide substantially improved PSF suppression and reveal the disk rings more clearly within the coronagraphic region. We also showcase the reduction in over-subtraction within the disk region from using the full library as opposed to only I~Car in Figure~\ref{fig:one star}.

\section{Results} \label{sec: results}
In this section, we present the final JWST/NIRCam reductions and the results of our search for the HD~97048 kink-planet candidate. We first describe the PSF-subtraction results, then present the candidate source analysis and derived detection limits.

\subsection{Final Image Products}
Our ADI results are shown in the top row of Figure~\ref{fig:Reductions}. As in Figure~\ref{fig:ALMA}, we indicate the predicted location of the proposed kink planet (adjusted for Keplerian rotation; 3.6$\degree$CCW on sky) with a black outlined region. A companion candidate, CC1, is identified clockwise of the outlined region in F200W ADI, and is further discussed in \S\ref{sec: cc1 results}. Although the panels in Figure~\ref{fig:Reductions} are cropped to a radius of 2\farcs5, we inspected the full field of view 
and identified only known background stars apart from CC1.  

The disk rings and much of the stellar PSF are suppressed in the F200W ADI residuals, although residuals remain along the western, forward-scattering side of the rings. The F444W ADI residuals exhibit extended features along the northeast and southeast directions. These features are absent in the RDI reductions and are therefore unlikely to represent extended astrophysical structure. 
Instead, they most likely arise from incomplete subtraction of the bright, marginally resolved, elliptical inner disk during ADI processing.
The disk rings are not clearly recovered in the F444W ADI residuals.

The RDI results are shown in the second row of Figure~\ref{fig:Reductions}. The F200W RDI image clearly resolves the disk rings and reveals a clump at the location of CC1. This clump is highlighted in Figure~\ref{fig:CC1}, and we discuss this feature more in \S\ref{sec: cc1 discussion}. The F444W image exhibits lower spatial resolution and stronger contamination from residual disk emission, resulting in poorer recovery of the disk structure. No point sources are detected in the F444W RDI residuals.

\subsection{Companion Candidate} \label{sec: cc1 results}
In two-roll ADI reductions, a companion would appear as a positive point source accompanied by characteristic negative side lobes offset by $10\degree$ on either side. A demonstration of an injected companion after two-roll ADI is shown in the top row of Figure~\ref{fig:two rolls and injection}. 
CC1 exhibits this characteristic morphology in Figure~\ref{fig:CC1}. It lies within the same millimeter-continuum dust gap as the planet predicted by \citet{Pinte2019}, at a projected separation of $0\farcs40$, consistent with their estimate of $0\farcs45\pm0\farcs1$. However, it is displaced clockwise from the predicted location by $34^\circ$ in position angle, outside their quoted $\pm10^\circ$ range (Figure~\ref{fig:alma location with cc1}).
The location predicted by \citet{Pinte2019} assumes a circular orbit coplanar with the disk, with the planet situated in the midplane directly beneath the kink. Adopting different orbital assumptions, such as an eccentric or inclined orbit, could yield different estimates of the planet's mass and location. Whether such models could reproduce the observed kink with a planet at CC1's position remains to be tested.

Excluding the side lobes, CC1 possesses a peak signal-to-noise ratio (SNR) of 5.3 in F200W using the {\tt VIP snr} function which accounts for small-sample statistics. In Figure~\ref{fig:SNR},
we show SNR maps of the region within the scattered-light disk in both F200W and F444W. CC1 is the only point source with an SNR greater than 5 in F200W, and has no corresponding signal in F444W.
We discuss uncertainties surrounding CC1's nature in \S\ref{sec: cc1 discussion}, and in \S\ref{sec: CC1 constraints} we place CC1 in the context of past kink-planet detection efforts (\S\ref{sec:previous}) given our own detection limits (\S\ref{sec:fluxlimits}) and mass estimates (\S\ref{sec:masslimit}).

\begin{figure*}[htpb!]
\includegraphics[width=\textwidth]{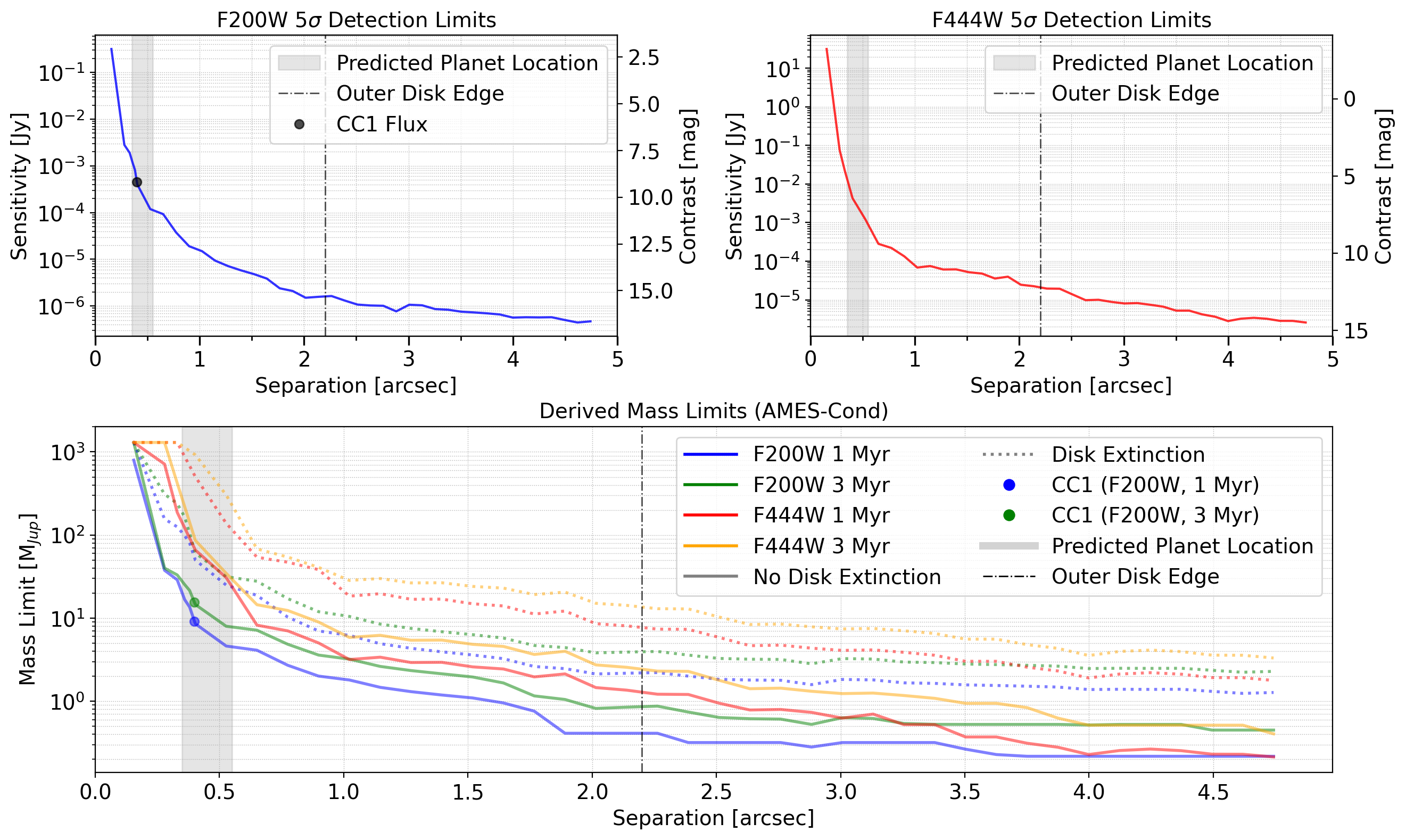}
    \caption{
    Detection limits from the ADI results. In all panels the radial outer edge of the scattered-light disk as seen by NIRCam is represented by the vertical dash-dot line, while the expected radial range of the kink planet is represented by the vertical gray bar. \textbf{Top:} $5\sigma$ flux sensitivity and corresponding contrast in magnitudes for F200W (\textbf{left}) and F444W (\textbf{right}). In the left panel we plot a point showcasing CC1's radial separation and flux corrected for ADI and coronagraphic effects. {\bf Bottom:} Planet-mass detection limits for 1 and 3 Myr AMES-Cond models corresponding to the above flux sensitivities. The dotted curves illustrate the effect of local extinction using the \citet{Cugno2025} extinction model as an illustrative benchmark. The blue and green dots show CC1's predicted mass for those corresponding evolutionary tracks without extinction.}
    \label{fig:contrast}
\end{figure*}

\subsection{Planet Detection Limits} \label{sec:fluxlimits}
We compute detection limits using only the ADI reductions. The RDI residuals retain substantial disk structures, including rings and gaps. Consequently, no regions within an image-plane radius of 2\farcs2 (the outer edge of the scattered-light disk) can be reasonably approximated as containing only background noise. 

We follow the approach used in previous high-contrast imaging studies of circumstellar disks and derive 5$\sigma$ detection limits under the assumption of locally Gaussian noise (\citealt{Wagner2024, Cugno2024, Uyama2025,Lin2026}). We note that this assumption does not fully capture non-Gaussian residuals \citep{Bonse2023}, or correlated residuals; a more rigorous treatment of these effects will be the subject of future work.

To compute detection limits, we developed a custom algorithm based on the aperture photometry framework implemented in the {\tt VIP} contrast estimation routines. 
We first estimate the noise, $\sigma$, as a function of radial separation from the Gaussian-scaled median absolute deviation of fluxes measured in FWHM-sized apertures distributed within annuli in the ADI residual image. 
We adopt $5\sigma$ as the nominal threshold for identifying point-source candidates. We then account for small-sample statistics using the Student-$t$ prescription of \citet{Mawet2014}. To maintain a false-positive probability equivalent to a one-sided Gaussian $5\sigma$ threshold, we define the separation-dependent threshold
\begin{equation}
    \tau(r) = t^{-1}_{N(r)-1}[\Phi(5)]\sqrt{1+\frac{1}{N(r)}}
\end{equation}
where $N(r)$ is the number of independent resolution elements at separation $r$ excluding the hypothetical planet aperture, $\Phi(5)$ is the cumulative probability of the standard normal distribution at $5\sigma$, and $t^{-1}_{N(r)-1}$ is the inverse cumulative distribution function of the Student-$t$ distribution with $N(r)-1$ degrees of freedom. The corresponding one-sided false-positive probability is $1-\Phi(5)\simeq2.87\times10^{-7}$. Thus, $\tau(r)$ approaches 5 at large separations, but exceeds 5 where only a small number of independent resolution elements are available. 

ADI can suppress the recovered planet signal through self-subtraction, particularly at small angular separations. We quantify this loss using the throughput, $T_{\rm ADI}(r)$, measured by injecting synthetic planets into the data and recovering them after PSF subtraction. For each injected planet, the throughput is defined as the fraction of recovered flux
\begin{equation}
T_{\rm ADI}(r)=\frac{F_{\mathrm{recovered}}(r)}{F_{\mathrm{injected}}(r)}.
\end{equation}

We measure the throughput by generating synthetic PSFs with {\tt STPSF} \citep{Perrin2014}, injecting them into the {\tt calints} files over a range of radial separations and position angles, and repeating the full ADI reduction. Because the off-axis coronagraphic PSF broadens slightly with separation from the optical axis, we account for this variation when defining the FWHM aperture used for both the noise and throughput measurements. At each radial separation, we take the median throughput over all injected position angles and interpolate these values onto the radial sampling of the sensitivity curve. 

Finally, we account for flux loss due to attenuation of the coronagraphic mask by applying the coronagraphic transmission function\footnote{We caution that this theoretical transmission function increasingly underestimates throughput as it approaches the coronagraphic mask, and thus PSF-injection-recovery methods should be employed instead at separations closer than 0\farcs35 where the transmission function begins to underestimate throughput by 10\%.}
\begin{equation}
    T_{\rm mask}(r) = \left(1 - \left(\frac{2J_1(\varsigma r)}{\varsigma r}\right)^2\right)^2
\end{equation}
where $r$ is the angular separation from the coronagraphic mask
center, $\varsigma=3.29\,\mathrm{arcsec}^{-1}$ sets the angular
scale of the MASK335R transmission profile, and $J_1$ is the
Bessel function of the first kind of order one \citep{Krist2009}. At the location of CC1 our transmission value is 0.13, indicating that 87\% of the light is attenuated. 
The resulting small-sample-corrected $5\sigma$ planet-flux detection limit is
\begin{equation}
F_p(r) = \frac{\tau(r)\sigma(r)}{A_p(r)T_{\rm ADI}(r)T_{\rm mask}(r)},
\end{equation}
where $A_p (r)$ is the fraction of the total PSF flux enclosed within the FWHM aperture. 

We convert these flux limits to contrast using the unresolved flux of HD~97048, $F_\star$. Because the hot inner disk contributes significantly to the unresolved near-infrared emission \citep{Maaskant2013}, we adopt the total observed system flux rather than the stellar photospheric flux alone. Fitting the $0.2$--$10\,\mu$m spectral energy distribution compiled from VizieR yields unresolved fluxes of 2.1~Jy (6.4 mag) in F200W and 1.6~Jy (5.1 mag) in F444W, consistent with the estimates of \citet{Doucet2007}. We define the flux contrast as
\begin{equation}
\Delta F(r) = \frac{F_p(r)}{F_\star},
\end{equation}
and convert it to a magnitude difference.

Our $5\sigma$ sensitivity in Jy and the corresponding contrast in magnitudes are shown in the top row of Figure~\ref{fig:contrast}. At the location of the proposed kink planet, we achieve a sensitivity of $\sim2.6\times10^{-4}$Jy in F200W, corresponding to a contrast of $\sim9.8$ mag. Owing to the higher residual noise in F444W, the detection limits are shallower, reaching a sensitivity of $\sim2.7\times10^{-3}$Jy, corresponding to a contrast of $\sim6.9$ mag. 

The throughput-corrected F200W flux of CC1 is \(\sim4.5\times10^{-4}\) Jy, placing it above the local \(5\sigma\) sensitivity limit ($5.3\sigma$), as indicated by the CC1 marker in the top-left panel of Figure~\ref{fig:contrast}. 

\subsection{Limits on Planet Mass}\label{sec:masslimit}

Our $5\sigma$ sensitivity limits can be converted to a corresponding planet mass using evolutionary isochrones. The conversion to planet mass depends on the observational distance of the star, expected age of the observed planets, and assumed planet formation mechanism. Planets that were formed primarily via local gravitational instability will retain their initial entropy and are expected to be hot and bright in the NIR. These are colloquially referred to as ``hot-start" planets. Planets that formed primarily via core-accretion will lose a significant fraction of their initial entropy through collisions and thus be colder and dimmer in the NIR. These are referred to as ``cold-start" \citep{Marley2007}.

We use the AMES-Cond evolutionary models \citep{Baraffe2003} to convert our $5\sigma$ detection limits into planet mass limits, as shown in the bottom row of Figure~\ref{fig:contrast}. For comparison, detection limits derived using the core-accretion-based evolutionary models of \citet{Linder2019} are presented in  Figure~\ref{fig:contrast_linder}. These limits generally offer a more conservative estimate of planet mass within the NIR disk region assuming cold and dim planets that are not favorable for NIR detection.

There are currently no published constraints on the age of the proposed kink-producing planet. Since the HD~97048 system is approximately 3.5 Myr old, we adopt 3 Myr as a representative older planet age. Both evolutionary models extend down to an age of 1 Myr. To assess whether this lower limit is physically plausible, we note that the proposed planet resides within a disk gap at a radius of approximately 130 au. Hydrodynamic simulations indicate that giant planets typically open observable gaps within a few hundred orbital periods, depending on the planet mass and disk viscosity \citep{Dong2015,Dong2017}. The predicted kink planet could therefore have produced the observed gap on a timescale shorter than 1~Myr.

Assuming a planet age of 1 Myr and neglecting extinction from the disk dust, we are sensitive to planets with masses of 6.6~$M_{\rm Jup}$ at the expected planet location (0\farcs45) in F200W. In F444W, however, we are only sensitive to brown-dwarf-mass objects.
At the outer edge of the scattered-light disk (2\farcs2), our limits improve to 0.4~$M_{\rm Jup}$ in F200W and 1.3~$M_{\rm Jup}$ in F444W. Adopting an age of 3 Myr increases the inferred mass limits, with the magnitude of the increase depending on the filter, evolutionary model, and radial separation.

We indicate CC1's mass estimates for both 1 Myr and 3 Myr ages in the bottom panel of Figure~\ref{fig:contrast}. In the no-extinction scenario, the inferred masses of $9.2~M_{\rm Jup}$ (1 Myr) and $15.5~M_{\rm Jup}$ (3 Myr) are at the threshold of our corresponding F200W $5\sigma$ detection limits.

These mass limits are a lower limit because they neglect extinction by the protoplanetary disk. Extinction due to interstellar medium (ISM) dust is expected to be negligible assuming the $A_V=0.9$~mag estimates from \cite{Fairlamb2015}. To estimate the potential impact of circumstellar disk extinction, we adopt the methodology of \citet{Cugno2025}. Their extinction measurements are based on observations of a background star viewed through the AS~209 outer disk gap. Because these measurements are specific to AS~209, whose dust properties and disk geometry can differ from those of HD~97048, they should be regarded as an illustrative benchmark rather than a quantitative estimate for this system. \citet{Cugno2025} consider both wavelength-dependent ISM-like extinction ($A_V$) and wavelength-independent (``gray") extinction produced by large dust grains ($A_{\rm gray}$). Their best-fitting models give ISM extinctions of 5.9 mag for the 2024 observing epoch and 3.9 mag for the 2005 epoch, together with a gray extinction of 8.0 mag in 2024. Assuming their fixed ratio between the two extinction components, we obtain $A_{\rm gray}^{2005}=8.0(3.9/5.9)\simeq5.3$ mag.

Using the extinction law of \citet{Cardelli1989}, we calculate the extinction at our observing wavelengths and combine these values with the extinction estimates of \citet{Cugno2025}. Assuming that an embedded planet lies near the disk midplane, we further assume that its light traverses half of the material along the line of sight to the background star through the AS~209 disk. This yields estimated extinctions of 2.9 mag in F200W and 2.7 mag in F444W, using Equations 2a and 2b of \citet{Cardelli1989}. 
Including this illustrative extinction increases the 1 Myr mass limits at the edge of the HD~97048 NIR disk to approximately 2.2~$M_{\rm Jup}$ in F200W and 7.9~$M_{\rm Jup}$ in F444W. At the location of the proposed kink planet, we are sensitive only to companions more massive than 10~$M_{\rm Jup}$ with extinction. 
If the local extinction is comparable to these estimates, the intrinsic planet luminosity would need to be higher, increasing the inferred planet mass for CC1.

\section{Discussion} \label{sec: discussions}
In this section, we evaluate whether CC1 is astrophysical (\S\ref{sec: cc1 discussion}), place CC1 in the context of previous observational constraints (\S\ref{sec:previous}), discuss the implications and remaining uncertainties regarding the kink-planet interpretation  (\S\ref{sec: CC1 constraints}), and examine the resolved scattered-light morphology and polarization of the disk (\S\ref{sec:diskmorphology}).

\subsection{
Assessing the Nature of CC1} \label{sec: cc1 discussion}
We caution the reader that imperfect inter-roll registration can produce companion-like ADI residuals resembling CC1. 
The presence of residual PSF structure in our ADI images indicates that the inter-roll registration, although visually well aligned, is not perfect. To illustrate the resulting risk, we perform a mock ADI experiment using {\tt STPSF} and show the result in Figure~\ref{fig:mock ADI}. We offset the stellar position in Roll~2 by 0.1 pixels (0\farcs0031) relative to Roll~1. The resulting ADI image produces companion-like residuals at several locations. Both the magnitude and direction of the misregistration affect the number and brightness of these spurious signals.

We inspect the two roll-angle subtractions separately in Figure~\ref{fig:two rolls and injection}. Positive flux is present at CC1's position in both rolls, accompanied by a single negative side lobe at the expected location, though the signal is brighter in Roll~2. This is noteworthy because CC1 lies close to a stellar satellite spot in that roll. Given this proximity and the potential for imperfect inter-roll registration to produce companion-like residuals, we cannot determine whether CC1 is astrophysical or an ADI artifact.

The presence of a clump at CC1's position in the F200W RDI image provides support for an astrophysical origin. As a consistency check, we inject a negative-flux synthetic planet at this position, with a flux density equal in absolute value to that measured for CC1 in the ADI reduction, and repeat the RDI reduction. This removes the clump (Figure~\ref{fig:CC1}, bottom right), consistent with a compact source of the inferred brightness. We note, however, that nonlinear effects of deconvolution, disk structure from Ring 1, and residual PSF emission can impact the flux of injected planets.

To assess whether CC1 could be a background object, we constrain its F200W--F444W color and compare it with objects in the JADES DR5 survey \citep{Robertson2026} in Figure~\ref{fig:JADES}. 
In F200W, CC1 has a flux density of $4.5\times10^{-4}$~Jy, corresponding to 15.6~mag (\S\ref{sec:fluxlimits}). 
Because CC1 is not detected in F444W, we adopt a $3\sigma$ upper limit on its flux, corresponding to a lower limit of 12.2~mag. 
We compare CC1 with JADES sources in color--magnitude space under two extinction assumptions: no extinction and the $A_V+A_{\rm gray}$ prescription of \citet{Cugno2025} adopted for CC1 in \S\ref{sec:masslimit} (but using the full rather than half disk column for background sources). To ensure that all sources have a reasonable magnitude for detection with NIRCam, we retain only JADES sources with a positive flux and SNR greater than 5 in both F200W and F444W. Without extinction, 23 JADES sources are at least as bright as CC1 in F200W (\(m_{\rm F200W}\leq15.6\)) and fainter than our F444W detection limit (\(m_{\rm F444W}>12.2\)). None remain as bright after applying the full disk extinction. 

Under the no-extinction assumption, the 23 qualifying sources in the $209~\mathrm{arcmin}^{2}$ JADES GOODS-S survey area \citep{Robertson2026} yield a surface density of $\Sigma=3.06\times10^{-5}~\mathrm{arcsec}^{-2}$. Assuming a spatially uniform Poisson distribution, the probability of at least one such source falling within CC1's projected separation, $\rho=0\farcs4$, is $P=1-\exp(-\Sigma\pi\rho^{2})\simeq1.5\times10^{-5}$. This low probability disfavors a chance alignment with a background source represented by the JADES sample.

\subsection{Constraints from Previous Kink-Planet Searches} \label{sec:previous}
There have been no previous candidate planet detections at the location of the proposed kink planet.
The first planet mass estimates were reported in \citet{Ginski2016}. They observed HD~97048 with the Very Large Telescope (VLT)/SPHERE/IRDIS in broad-band $J$ polarized intensity and in H2/H3 total intensity using ADI, and also presented archival VLT/NaCo $H$- and $K_s$-band polarized-intensity data. Their TLOCI-reduced ADI data reach a $5\sigma$ contrast of approximately $\Delta H \simeq 12.8$~mag at the later predicted planet separation of $0\farcs45$. Using BT-Settl evolutionary tracks, an age of 2.5~Myr, and a stellar magnitude of 6.67~mag, \citet{Ginski2016} converted this contrast to a mass limit of approximately $3\,M_{\rm Jup}$. \citet{asensio-torres2021} subsequently reanalyzed the same SPHERE observations and obtained a similar contrast limit. 

Different evolutionary tracks offer different assumptions on planet temperature, and thus brightness for a given age. Therefore, for a more direct comparison with our own limits, we recast the $\Delta H \simeq 12.8$~mag contrast using our adopted 1~Myr AMES-Cond models, approximating the SPHERE H2/H3 photometry with the F162M filter. This gives a mass limit of approximately $1.4\,M_{\rm Jup}$ when local disk extinction is neglected. Notably, these limits are the deepest to date, about a factor of 4.7 lower in inferred planet mass than the JWST F200W limit. At the location of CC1 (0\farcs4), the limit decreases to 12.4 mag, corresponding to $1.6\,M_{\rm Jup}$ under the same evolutionary model. 

The independent NACO-ISPY $L^\prime$-band observations of \citet{Cugno2023ISPY} reached a contrast of $\Delta L^\prime\simeq7.9$~mag at the predicted kink-planet location, sensitive only to brown dwarfs.
\cite{Juillard2024} provided estimates of planet mass within the disk gaps using the VLT/SPHERE Ks-band dataset from \citet{Ren2023}. The authors determine a planet as small as $0.5\,M_{\rm Jup}$ could be responsible for the disk gap at $0\farcs45$. Though the authors do not explicitly state $5\sigma$ detection limits, they report a ``marginal detection" of the injected planet at a contrast of $3\times10^{-5}$. Using their stellar Ks band magnitude of 6.4 mag (in agreement with our own), and our AMES-Cond evolutionary track, we obtain a planet mass of $2.4\,M_{\rm Jup}$ for 1Myr assuming no disk extinction, deeper than the $5\sigma$ JWST F200W limit. 

\citet{Zurlo2020} observed HD~97048 with VLT/SPHERE/ZIMPOL in narrow-band H$\alpha$ imaging to look for planet accretion signatures. No accreting companion was detected at the expected location of the proposed kink planet. From their contrast curve,  the apparent H$\alpha$ flux limit at the predicted planet location is approximately $6\times10^{-16}~{\rm erg~s^{-1}~cm^{-2}}$. For a $2$--$3~M_{\rm Jup}$ planet, as inferred by \citet{Pinte2019}, and adopting the same H$\alpha$--accretion-luminosity conversion and planet radius assumed by \citet{Zurlo2020}, this flux limit corresponds to an accretion-rate limit of $\dot{M}_p \simeq (1$--$2)\times10^{-9}~M_{\rm Jup}~{\rm yr}^{-1}$. The corresponding mass-doubling time is of order $1$~Gyr, about $10^3$ times longer than the likely age of the planet. Thus, if the proposed planet is present, it was not undergoing strong, unobscured H$\alpha$-bright accretion at the epoch of the \citet{Zurlo2020} observations.

\subsection{CC1 Mass and Detection Constraints} \label{sec: CC1 constraints}
The $\sim2$--$3\,M_{\rm Jup}$ planet predicted by \citet{Pinte2019} falls below our most optimistic JWST detection limits at the predicted location, assuming an age of 1~Myr and no local disk extinction.
Under these same assumptions of a 1~Myr planet and no local disk extinction, previous observations with VLT/SPHERE have reached deeper to $1.6~M_{\rm Jup}$, and thus should have detected a $9.2\,M_{\rm Jup}$ planet at 0\farcs4.
One possible explanation is that CC1 varies in brightness between epochs.
Variation in protoplanet detectability has been seen before, such as the variation seen in H$\alpha$ accretion of the PDS~70 planets leading to non-detections at some epochs \citep{Close2025,Zhou2025}. Although comparable variability has not yet been established in thermal-infrared emission, variable obscuration by unevenly distributed circumplanetary material could have rendered CC1 fainter during the 2016 SPHERE observations.

Orbital motion on an eccentric or mutually inclined orbit provides another possible source of variable obscuration. We adopt an illustrative semimajor axis of $95$~au, approximately the radius obtained by deprojecting CC1's $0\farcs40$ separation assuming it lies in the disk midplane. Around the $2.4\,M_\odot$ star, this gives $\sim5.5^\circ$ of mean orbital motion over the approximately nine-year baseline. As an illustrative example, over the nine-year temporal baseline, an eccentricity of $e=0.2$ or an inclination of $10^\circ$ relative to the disk would permit radial or vertical displacements of up to approximately $2$ or $1.6$~au, respectively, depending on orbital phase. Such displacements could change the intervening dust column if CC1 lies near a sufficiently sharp radial or vertical opacity gradient, although the available data do not establish whether this condition is satisfied.

The mass inferred for CC1 using AMES-Cond evolutionary models is higher than the $2$--$3\,M_{\rm Jup}$ favored by the kinematic interpretation of \citet{Pinte2019}, whose $5\,M_{\rm Jup}$ planet on a circular and coplanar orbit produced a perturbation that was too large and extended over too broad a velocity range. 
However, the photometrically inferred mass is strongly model dependent: evolutionary models remain poorly constrained at ages of $1$--$3$ Myr, particularly for potentially embedded or accreting planets. The inferred mass should therefore be treated with caution. In addition, the effects of orbital eccentricity and inclination on the kinematically inferred mass could be explored in more detail, and could alter the required planet mass to produce the kink. Thus, if CC1 is astrophysical, its association with the velocity kink cannot be excluded on the basis of the AMES-Cond mass estimate alone.

The discrepancy between CC1's photometric mass and the kinematically inferred mass could be reduced if some of its measured F200W flux arises from surrounding material rather than the planetary photosphere. Given CC1's proximity to Ring~1, disk scattered light could contaminate its photometry. Attributing this additional flux to the planetary photosphere would overestimate the mass under the adopted evolutionary models. CC1 could therefore be less massive than the inferred $9.2\,M_{\rm Jup}$, although whether this can reconcile its brightness with a $2$--$3\,M_{\rm Jup}$ planet remains untested.

Estimates based on the morphology of the gap between Rings~1 and 2 generally favor lower planet masses than CC1's nominal photometric mass. \citet{Ruzza2025} inferred planet mass $M_p=0.59^{+0.14}_{-0.15}\,M_{\rm Jup}$, together with viscosity $\alpha\simeq2\times10^{-3}$, aspect ratio $H/r\simeq0.04$, and Stokes number $\mathrm{St}\simeq0.037$ (see Table E.1 in their manuscript). \citet{Dong2017} obtained $0.4$--$4\,M_{\rm Jup}$ for $10^{-4}\lesssim\alpha\lesssim10^{-2}$. Orbital configuration introduces additional model dependence: inclined planets can open shallower gas gaps than coplanar planets of the same mass \citep{Zhu2019}, although whether this effect can reconcile CC1 with the observed gap morphology remains to be tested.

The proposed planet lies in a regime where direct imaging is intrinsically difficult: small angular separation, bright structured disk scattered light, and possible extinction through the disk all reduce sensitivity. 
Deeper observations alone though may not be sufficient if the noise floor is set by structured disk scattered light. Future searches should therefore explore forward modeling and subtraction of the scattered-light disk; an approach that has been used to improve planet detection \citep{Wang2020,Quiroz2022, Chrisiaens2024}. 

\begin{figure*}[htpb!]%
    \centering
    \includegraphics[width=1\textwidth]{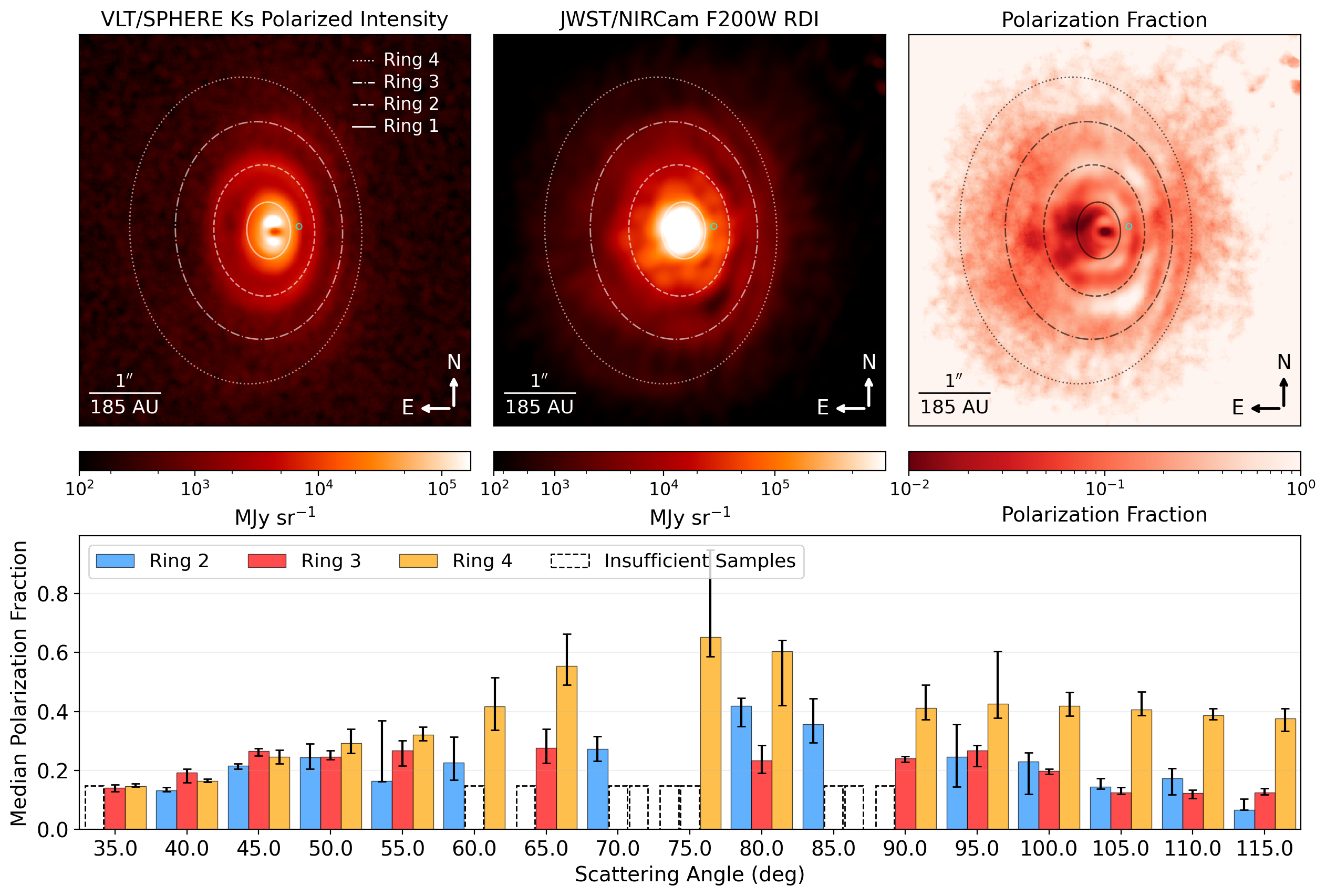}
    \caption{
    Comparison of JWST/NIRCam total-intensity and archival VLT/SPHERE polarized-intensity scattered light from the HD~97048 disk, used to estimate the polarization fraction at approximately $2\mu{\rm m}$.
    CC1's position is marked by the cyan circle in the top panels. 
    \textbf{Top Left and Middle}:
    comparison of the resolved disk for VLT/SPHERE polarized intensity (PI; \citealt{Ginski2024}) data and JWST/NIRCam F200W total intensity (I) RDI data. Disk rings are labeled following the naming convention of \citet{Ginski2016}.
    Both images are smoothed to comparable angular resolution to enhance the ring features. 
    \textbf{Top Right}: polarization fraction map of the disk, PI/I. All images are north-up, east-left. 
    \textbf{Bottom}: polarization fraction in Ring 2, 3, and 4 as a function of scattering angle, following the methods of \cite{Ginski2016} for scattering angle determination. Only bins with 3 or more points are shown for each angle. The error bars are determined through bootstrap sampling and may have uneven upper and lower bounds.}
    \label{fig:Polarization}
\end{figure*}

\subsection{Scattered-Light Morphology and Polarization}\label{sec:diskmorphology}
In Figure~\ref{fig:Polarization}, we compare our RDI-resolved disk with the polarized intensity VLT/SPHERE $K_s$-band observations obtained on 2019/05/24 shown in \cite{Ginski2024}. Both datasets have been smoothed with a Gaussian kernel having a FWHM of $0\farcs064$ \citep{Hammond2022} for SPHERE and $0\farcs08$ for NIRCam F200W, to enhance the visibility of the ring structures. This epoch is selected because it is the closest in wavelength to our F200W observations and provides the highest spatial resolution among the available $K_s$-band epochs. We clearly resolve Rings 2 and 3 (following the naming convention of \citealt{Ginski2016}), both of which are prominent in the polarized intensity image. We also detect Ring 4, whose faint signal is only marginally detected in the polarized-intensity data.
\begin{figure*}[ht!]%
    \centering
    \includegraphics[width=\textwidth]{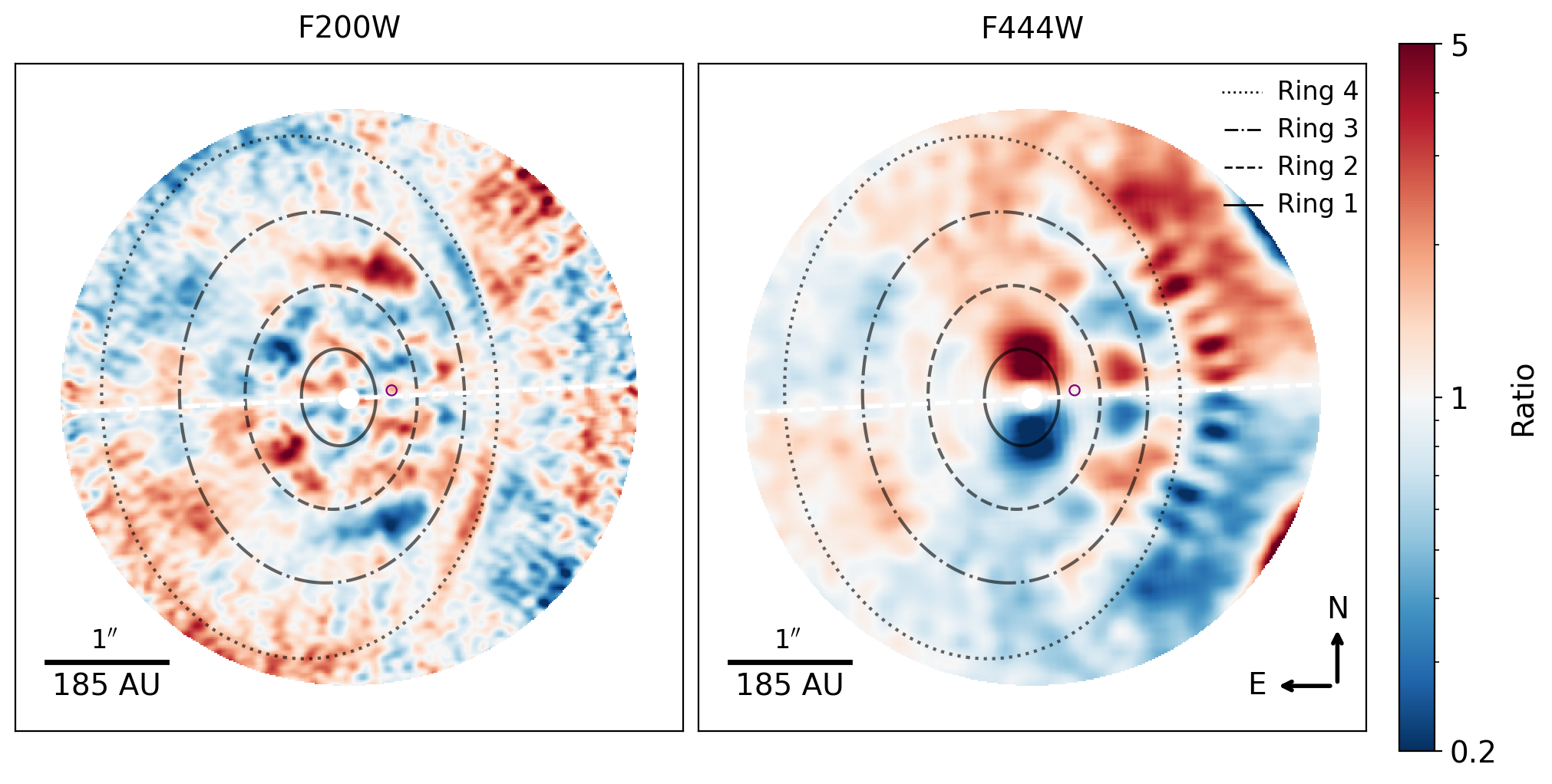}
    \caption{
    Minor-axis-reflection brightness ratio. The disk is mirrored about the minor axis and the original image is divided by the mirrored one. Red colors indicate regions that are brighter than their counterparts on the opposite side of the disk minor axis. Disk rings are marked. Both panels are north-up, east-left, and on the same spatial scale. We mask outer regions which are noise dominated. CC1's location is marked by the purple circle in each panel.}
    \label{fig:flip}
\end{figure*}

The SPHERE $K_s$-band wavelength differs from that of JWST F200W by only $\sim 9\%$ ($2.18$ versus $2.0~\mu{\rm m}$). We therefore combine our total-intensity image with the SPHERE polarized-intensity (PI) data to estimate the polarization fraction, $P_f$, across the disk at approximately $2~\mu{\rm m}$.
The polarization fraction can help distinguish disk scattered light from candidate companions, as scattered light is polarized whereas direct planetary emission is expected to be nearly unpolarized. To construct the polarization fraction map, we first resample the F200W image (0\farcs031 pixel$^{-1}$) to match the pixel scale of the SPHERE data (0\farcs01225 pixel$^{-1}$). We then apply the appropriate Gaussian smoothing to both the polarized intensity and total intensity images and define the polarization fraction as
\begin{equation}
P_f = \frac{PI}{I}.
\end{equation}

The resulting $P_f$ map is shown in the top right panel of Figure~\ref{fig:Polarization}. 
The highest apparent values of $P_f$ occur in the gap between Rings~2 and 3 and along the major axis of Ring~2, although the gap values should be interpreted with caution because the signal is low there.
As expected, the regions outside the scattered-light disk are dominated by noise. CC1's position is marked by the cyan circle in the map. 
We do not detect any localized depressions in $P_f$ that would indicate a candidate companion detected in total intensity but not in polarized intensity. The bright Ring 1 dominates this region of the polarization fraction map.

The bottom panel of Figure~\ref{fig:Polarization} shows $P_f$ as a function of scattering angle. We define the disk rings as ellipses using the disk geometry of \citet{Ginski2016}, adopting an inclination of 39.9\degree\ and a position angle of 2.8\degree. We find that the ring radii reported by \citet{Ginski2016} differ from those implied by the higher-resolution JWST observations. The updated de-projected radii presented by \citet{Roumesy2026} provide a closer match for Rings 1--3, with minor adjustments remaining within \citet{Ginski2024} reported uncertainties. Ring 4 was similarly adjusted while remaining within the quoted uncertainty reported by \citet{Ginski2016}. The adopted ring parameters are listed in Table~\ref{tab:rings}.

\begin{table}
\centering
\begin{tabular}{ccc}
\toprule
Ring & Deprojected radius [au] & RA-offset [mas] \\
\midrule
1 & 73  & 61  \\
2 & 169 & 122 \\
3 & 280 & 196 \\
4 & 394 & 380 \\
\bottomrule
\end{tabular}
\caption{
Deprojected ring radii and RA offsets of the ring centers from the stellar position.}
\label{tab:rings}
\end{table}

Within each ring, we perform aperture photometry with an aperture size matched to the PSF FWHM to measure $P_f$ as a function of position angle, following the method of \citet{Mullin2026}. The position angles are then converted to scattering angles using the prescription of \citet{Ginski2016} with the updated flaring component of $\beta=1.23$ and aspect ratio from \cite{Roumesy2026}. 
We estimate uncertainties using bootstrap resampling to quantify the sensitivity of the measured values to the finite sampling of points along each ring. As expected, Ring 4 exhibits the largest uncertainties. 

We find that the polarization fraction is lowest at small scattering angles and increases toward intermediate scattering angles, reaching a broad maximum between approximately $65\degree$ and $90\degree$, broadly consistent with the expected maximum at intermediate scattering angles for scattering-induced linear polarization (see, e.g., \citealt{Tazaki2019,Ginski2023}). The minimum polarization fractions occur on the forward-scattering, near-side minor axis of the disk ($PA\approx272.8\degree$), where scattering angles are smallest ($\sim35\degree$). In contrast, the total intensity is generally enhanced over the forward-scattering side of the disk relative to regions near $90\degree$. 
The overall enhancement of the total intensity data at forward-scattering angles, together with the reduced polarization fraction at these scattering angles, indicates anisotropic, preferentially forward scattering by the disk-surface dust, as expected for particles outside the Rayleigh regime \citep{Stolker2016,Tazaki2019,Ginski2023}. 
The maximum polarization fractions for each ring are moderate, with an average peak value of approximately 0.46, implying that polarized-intensity observations recover only a fraction of the total scattered light. Similar moderate polarization fractions have recently been reported in other protoplanetary disks (e.g., HD~100453; \citealt{Ma2025}), highlighting the complementary information provided by total- and polarized-intensity observations.

In Figure~\ref{fig:flip}, we examine brightness asymmetries between the two sides of the disk minor axis, adapting the polarized-intensity analysis of \citet{Ginski2024} to our total-intensity images. For each filter, we reflect the image about the minor axis and divide the original image by the flipped one to produce a ratio map. The two halves contain the same information, with reciprocal ratios at corresponding reflected positions. If both the disk structure and illumination are perfectly axisymmetric, with no shadows cast by the inner disk, the disk is expected to be symmetric about the minor axis. Deviations from this symmetry may indicate shadows or intrinsic nonaxisymmetric disk structure \citep{Marino2015, Benisty2017,debes2017}. 

Both F200W and F444W show azimuthal asymmetries that are broadly similar between the two filters, suggesting the possible presence of shadows or intrinsic nonaxisymmetry in the disk. The F200W ratio map differs from the polarized-light ratio map at $K$ band presented by \citet{Ginski2024}, which may reflect temporal shadow variability between the polarized and total intensity epochs, or differences between the total and polarized scattered-light properties of the dust. CC1's location is marked by a purple circle. We see signal above unity at CC1's position in F200W, with a corresponding signal below unity across the minor axis.

\section{Conclusions} \label{sec: conclusion}
We observed the Herbig disk HD~97048 with JWST/NIRCam at $2~\mu{\rm m}$ and $4.44~\mu{\rm m}$, with the primary goal of searching for the $2$--$3~M_{\rm Jup}$ kinematic planet candidate proposed by \citet{Pinte2019}. Our main conclusions are as follows:
\begin{itemize} 

    \item We identify a new companion candidate, CC1, in the F200W ADI reduction, detected at $5.3\sigma$ (Figure~\ref{fig:CC1}). CC1 lies at a projected separation of $0\farcs4$, within the radial separation uncertainty of the predicted kink planet at $0\farcs45\pm0\farcs1$, but is offset from its predicted position angle by $34^\circ$. A clump is detected in the F200W RDI at the same location. It is located within the same millimeter-continuum gap (Figure~\ref{fig:alma location with cc1}) and near the innermost scattered-light ring resolved by VLT/SPHERE (Figure~\ref{fig:Polarization}). If interpreted as a planet, its F200W brightness corresponds to a mass of $9.2~M_{\rm Jup}$, assuming an age of 1~Myr, the AMES-Cond evolutionary models, and no local disk extinction
    (Figure~\ref{fig:contrast}). Adopting an older age closer to that of the system, nonzero local disk extinction, or the cold-start evolutionary models discussed in Appendix~C would increase the inferred mass.

    \item The nature of CC1 remains uncertain. Its non-detection in F444W is consistent with the F444W brightness predicted by the adopted planet model and therefore does not disfavor the planet interpretation. Under the adopted evolutionary-model assumptions, CC1's inferred mass exceeds the $2$--$3\,M_{\rm Jup}$ favored by \citet{Pinte2019} for a planet on a circular orbit coplanar with the disk. However, evolutionary models are not well constrained for young, embedded planets, and the effects of eccentric or inclined orbits on the kinematic mass estimate remain to be quantified. 
    Its position in color–magnitude space disfavors a background galaxy resembling those in the JADES DR5 (Figure \ref{fig:JADES}).
    The dominant uncertainty is whether CC1 is astrophysical or instead produced by ADI systematics, including imperfect inter-roll registration near a PSF satellite spot (Figure~\ref{fig:mock ADI}) and residual structured scattered light from the disk.
    A second epoch confirmation is required to determine whether CC1 is a companion.
    
    \item At the planet location predicted by \citet{Pinte2019}, the F200W data reach a $5\sigma$ flux-density limit of $\sim2.6\times10^{-4}$~Jy, corresponding to a minimum detectable mass of $\sim6.6\,M_{\rm Jup}$ for a 1~Myr planet under the same model and extinction assumptions as above (Figure~\ref{fig:contrast}). If we instead apply the disk-extinction estimate inferred for AS~209 by \citet{Cugno2025} as an illustrative benchmark, the corresponding mass limit at the predicted planet location rises above $10~M_{\rm Jup}$. 
    Thus, our observations cannot exclude the $2-3\,M_{\rm Jup}$ planet predicted by \citet{Pinte2019}.

    \item The deepest $5\sigma$ limits within the scattered-light disk are reached near its outer edge, at $\sim 2\farcs2$ (\S\ref{sec:fluxlimits} and \ref{sec:masslimit}; Figure~\ref{fig:contrast}). There, the F200W data reach $\sim 1.7\times10^{-6}$~Jy, corresponding to a planet mass of $\sim 0.4~M_{\rm Jup}$ under the AMES-Cond models for a 1~Myr planet with no local extinction.

    \item The F200W RDI image clearly resolves disk Rings~2, 3, and 4, following the naming convention of \citet{Ginski2016} (\S\ref{sec:rdipsf} and \ref{sec:diskmorphology}; Figures~\ref{fig:Reductions} and \ref{fig:Polarization}, Table~\ref{tab:rings}). The disk is less clearly resolved in F444W because of the lower angular resolution. The JWST total-intensity image also recovers disk emission that is weak or incomplete in ground-based polarized intensity.

    \item By combining the NIRCam F200W total-intensity image with the SPHERE $K_s$-band polarized-intensity image, we estimate the polarization fraction of the disk at approximately $2~\mu{\rm m}$ (\S\ref{sec:diskmorphology}; Figure~\ref{fig:Polarization}). The disk shows local polarization fractions with peaks of $0.31$--$0.64$ at intermediate scattering angles. We do not find localized total-intensity excesses without polarized-intensity counterparts that would indicate bright embedded companions.

    \item Comparing the disk brightness across the minor axis, we find azimuth-dependent asymmetries in both F200W and F444W that may indicate shadows or intrinsic nonaxisymmetric disk structure (\S\ref{sec:diskmorphology}; Figure~\ref{fig:flip}). The F200W total-intensity ratio map differs from the nearby $K$-band polarized-intensity ratio map of \citet{Ginski2024}, possibly reflecting temporal changes in disk illumination or differences between total-intensity and polarized-intensity scattering.

\end{itemize}

\begin{acknowledgments}
We would like to thank the anonymous referee for providing thoughtful and constructive feedback, Christian Ginski for providing FITS files for the SPHERE observations of HD~97048, and Adam Johnson, Andre Fogal, Breanna Crompvoets, Chris Mann, Dori Blakely, Jinlin Li, Kaitlyn Hessel, Kan Chen, Klaus Stephenson, Max Kurzner, Peter Knowlton, Rosalind Liang, Scott Wilkinson, William Thompson, Xiaoyi Ma, and Zhuhai Li for their constructive discussions.
This work is based on observations made with the NASA/ESA/CSA James Webb Space Telescope.
The authors are grateful for support from NASA for the \textit{JWST}/NIRCam project under contract number NAS5-02105 (M. Rieke, University of Arizona, PI).
The data were obtained from the MAST at the Space Telescope Science Institute, which is operated by the Association of Universities for Research in Astronomy, Inc., under NASA contract NAS 5-03127 for JWST.
Some of the data presented in this article were obtained from the Mikulski Archive for Space Telescopes (MAST) at the Space Telescope Science Institute. The specific observations analyzed can be accessed via \dataset[doi: 10.17909/z6yp-1r04] {https://doi.org/10.17909/z6yp-1r04} (HD 97048) and \dataset[doi: 10.17909/v82k-5x71]{https://doi.org/10.17909/v82k-5x71} (RDI Reference Stars).
This paper makes use of the following ALMA data: ADS/JAO.ALMA\#2016.1.00826.S. ALMA is a partnership of ESO (representing its member states), NSF (USA) and NINS (Japan), together with NRC (Canada), MOST and ASIAA (Taiwan), and KASI (Republic of Korea), in cooperation with the Republic of Chile. The Joint ALMA Observatory is operated by ESO, AUI/NRAO and NAOJ. 
C.M. is supported by the Natural Sciences and Engineering Research Council of Canada (NSERC) through a Canada Graduate Scholarships – Doctoral (CGS-D) award (CGS D - 600093 - 2025). 
D.J.\ is supported by NRC Canada and by an NSERC Discovery Grant.
We acknowledge a humble dog named Winnie, whose companionship contributed significantly to the creation of the software of the same name, which is utilized herein. 
We used ChatGPT (OpenAI) to revise wording, check the manuscript for internal consistency, identify relevant literature, and assist with plotting code. The authors take responsibility for the final manuscript.

\end{acknowledgments}

\appendix

\counterwithin{figure}{section}
\renewcommand{\thefigure}{\thesection\arabic{figure}}

\section{RDI: Additional Figures}
\begin{figure}[h]
    \centering

    \begin{subfigure}{\textwidth}
        \centering
        \includegraphics[width=0.99\linewidth]{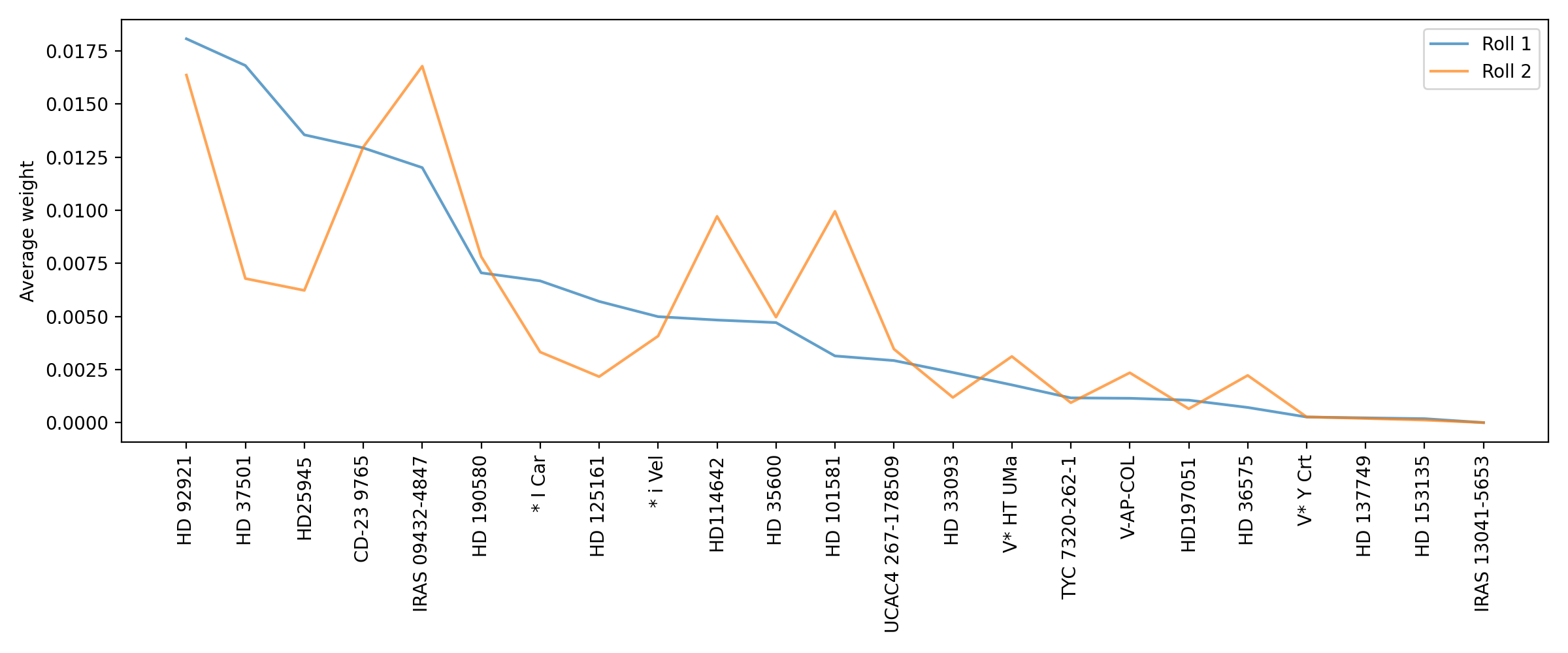}
    \end{subfigure}

    \vspace{0.5cm}

    \begin{subfigure}{\textwidth}
        \centering
        \includegraphics[width=0.99\linewidth]{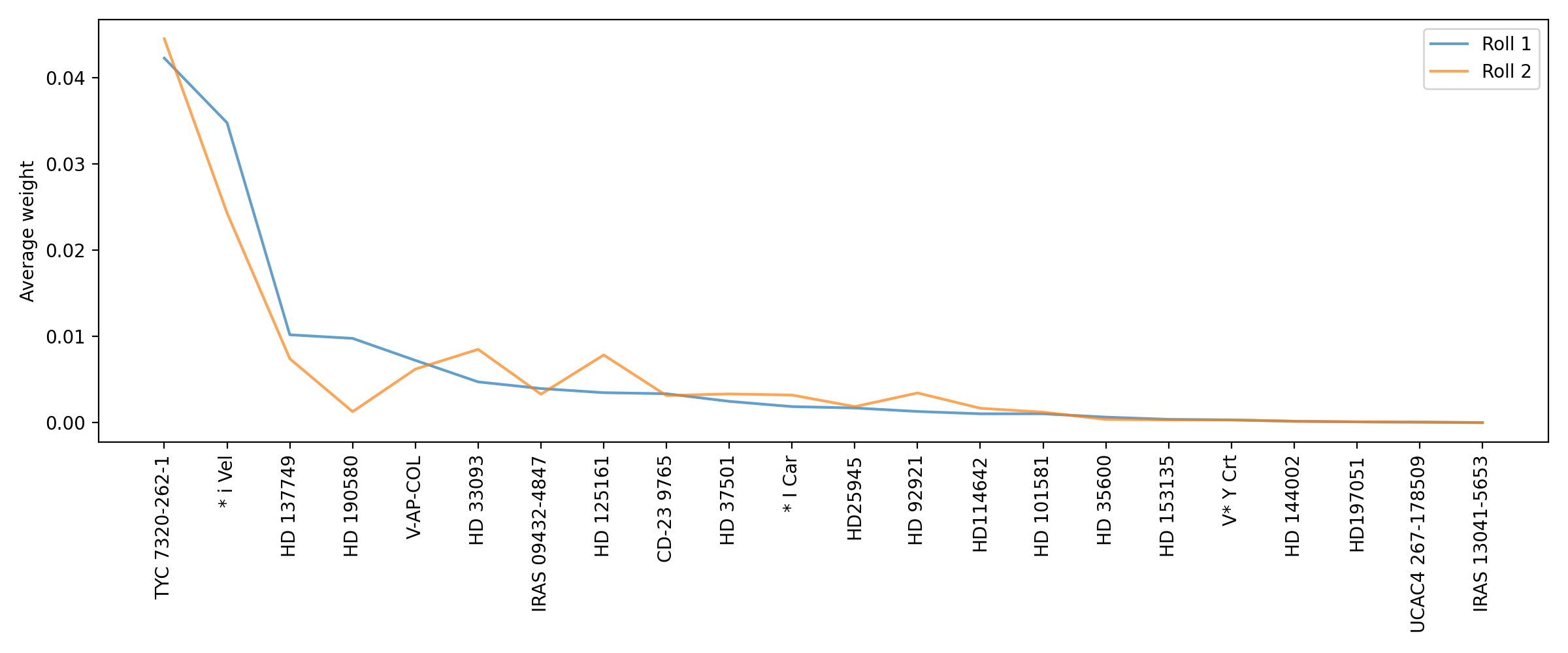}
    \end{subfigure}

    \caption{Average weighting assigned to each reference star in the HPF-RDI algorithm. Reference stars are ordered by their Roll~1 weights.
    \textbf{Top}: F200W, \textbf{Bottom}: F444W. }
    \label{fig:star_weights}
\end{figure}

\begin{figure*}[h]%
    \centering
    \includegraphics[width=0.8\textwidth]{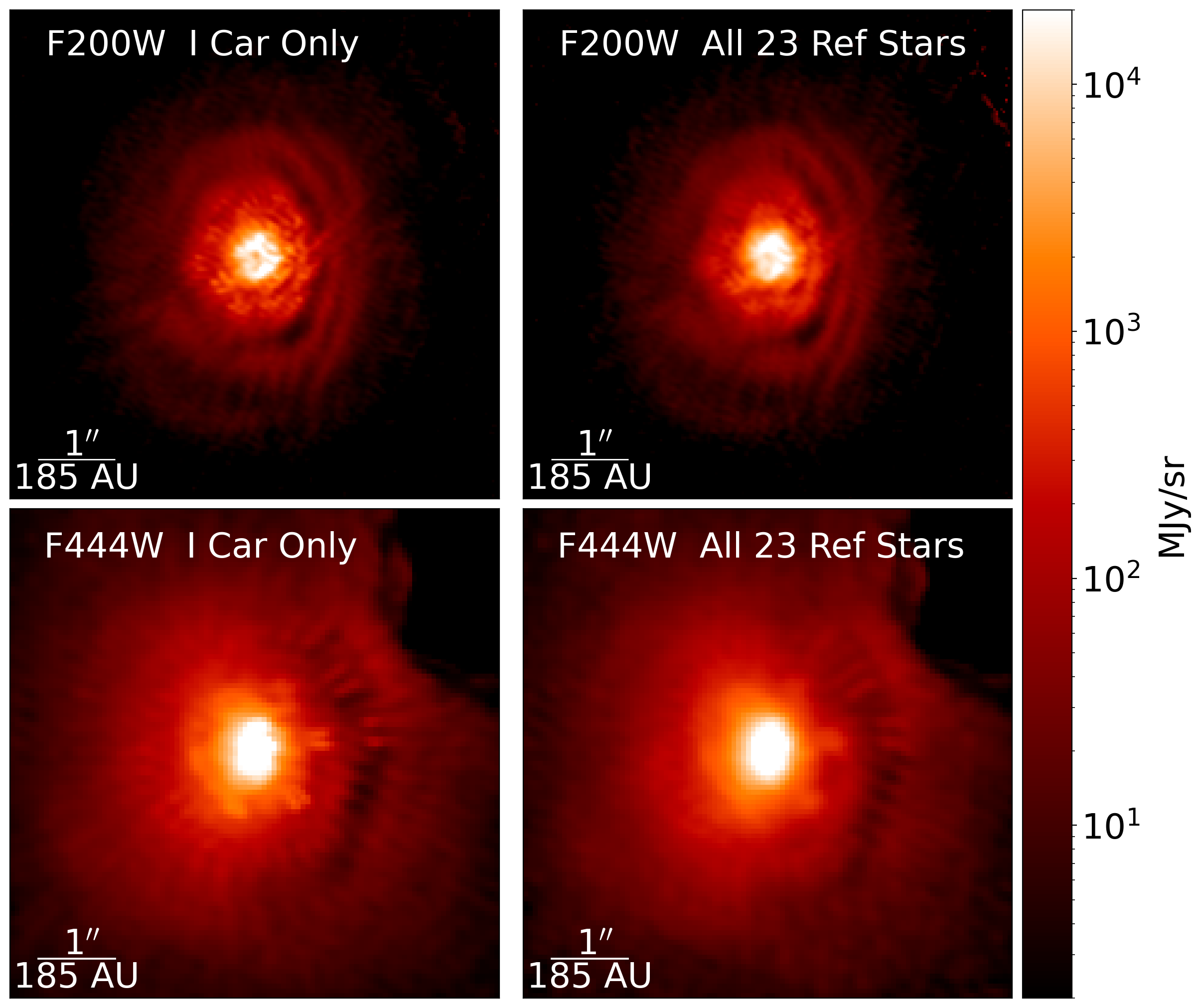}
    \caption{ 
    Comparison of HPF-RDI reductions using only the dedicated reference star (I~Car) observed in the same program  (\textbf{left}) 
    and the full 23-star reference library, comprising I~Car plus 22 additional reference stars (\textbf{right}). 
    All panels show HPF-RDI with deconvolution and are north-up, east-left, and on the same spatial scale. Note that the dark region in the upper right corner of F444W panels is a masked background star.}
    \label{fig:one star}
\end{figure*}

Here we examine the impact of using an extended reference-star library on the recovery of the disk rings and the suppression of PSF residuals. The single-reference-star reduction uses the dedicated reference star I~Car, observed in the same JWST program as HD~97048. For comparison, our extended PSF library consists of 23 reference stars obtained from {\tt MAST}. The average HPF weight assigned to each reference star in the extended-library reduction is shown in Figure~\ref{fig:star_weights}. The RDI reductions with the single reference star and with the extended library are shown in Figure~\ref{fig:one star}. 

\begin{figure*}[h]%
    \centering
    \includegraphics[width=0.8\textwidth]{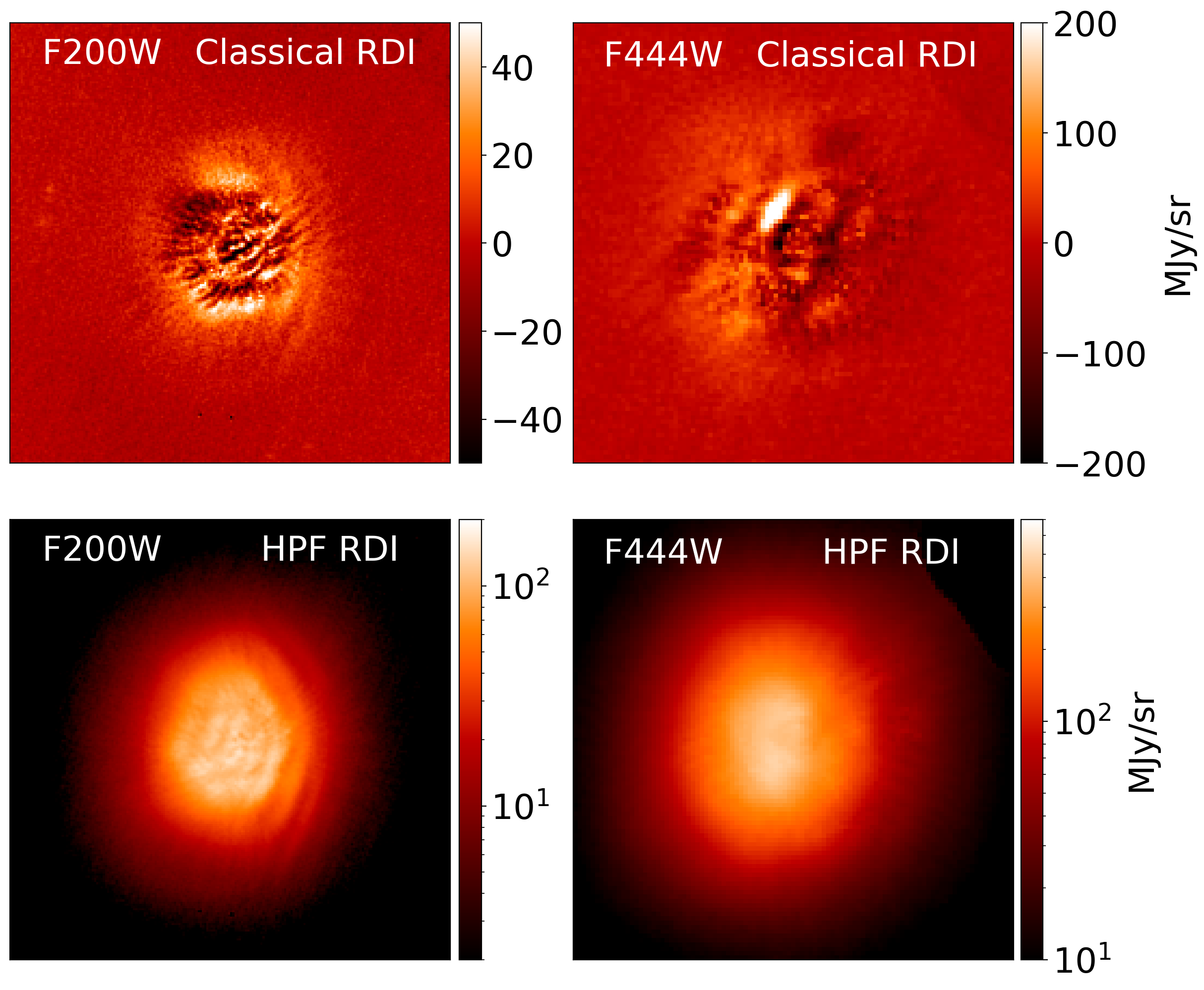}
    \caption{
    Comparison of classical RDI (\textbf{top}) and HPF-RDI (\textbf{bottom}) reductions with Winnie, prior to deconvolution. Classical RDI leaves strong central PSF residuals, while HPF-RDI improves PSF subtraction but leaves substantial unresolved central emission and blurred disk structure. All panels are north-up, east-left, and on the same spatial scale.}
    \label{fig:old RDI}
\end{figure*}

\begin{figure*}[h]%
    \centering
    \includegraphics[width=1\textwidth]{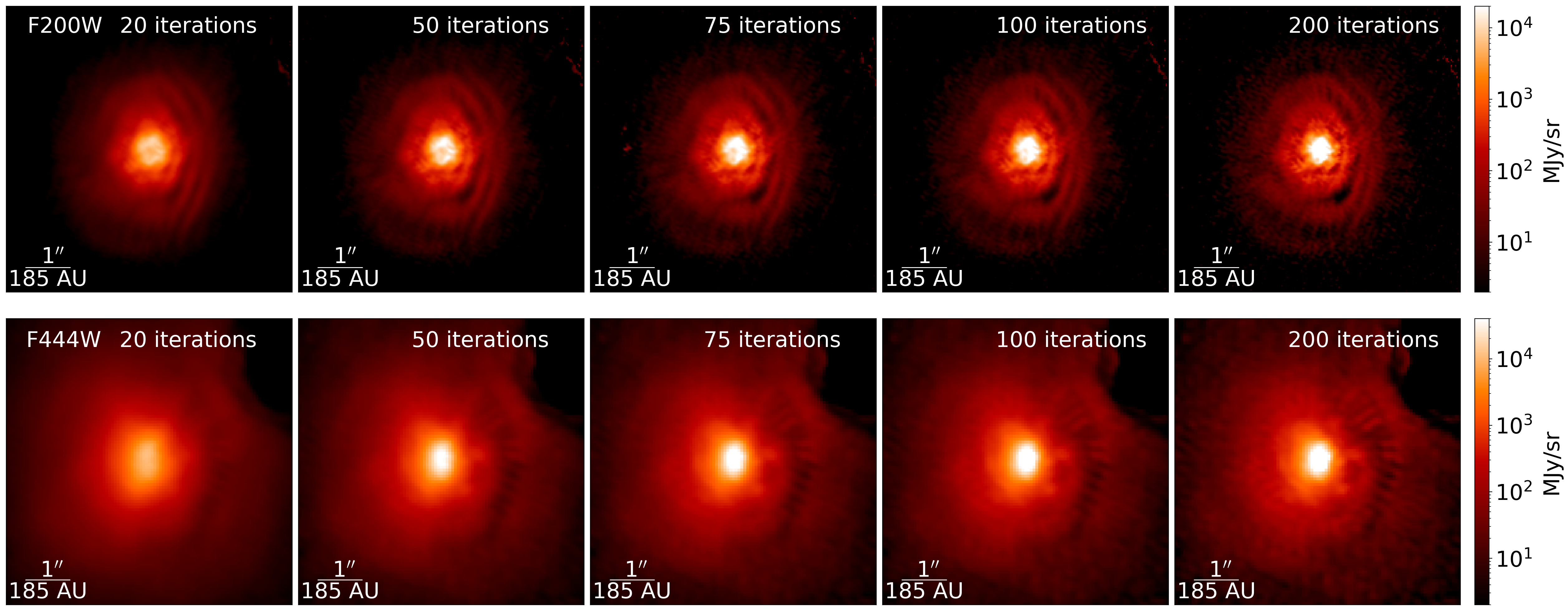}
    \caption{
    Effect of the number of deconvolution iterations on the recovered disk morphology.
    We find that the best balance of flux retrieval with noise suppression is 75 iterations for F200W and 100 iterations for F444W. All panels are north-up, east-left, and on the same spatial scale. Note that the dark region in the upper right corner of F444W panels is a masked background star.}
    \label{fig:Deconv}
\end{figure*}

In Figure~\ref{fig:old RDI}, we show alternative RDI reductions to illustrate the performance of our adopted method. The figure compares classical RDI and HPF-RDI with {\tt Winnie}. Both reductions are inferior to HPF-RDI followed by deconvolution: classical RDI produces strong over-subtraction in the central region of interest, while HPF-RDI alone leaves substantial residual PSF emission. Figure~\ref{fig:Deconv} shows the effect of varying the number of deconvolution iterations. We find that with fewer than 75 iterations the recovered disk flux remains suppressed and the rings appear blurred, whereas with more than 100 iterations the high-spatial-frequency noise becomes increasingly amplified. We therefore adopt 75 iterations for F200W and 100 iterations for F444W.

\section{ADI: Additional Figures}
\begin{figure*}[ht]%
    \centering
    \includegraphics[width=\textwidth]{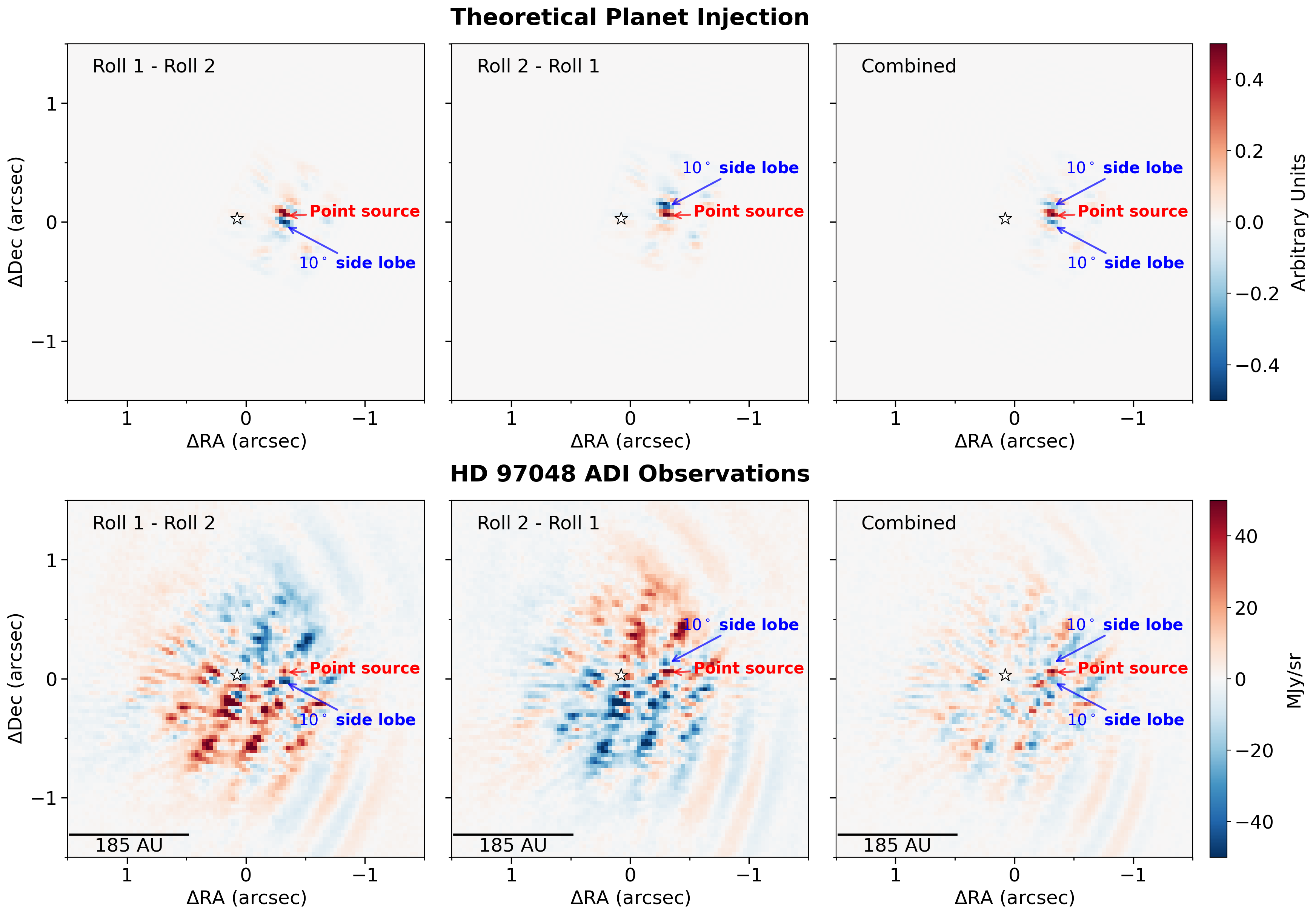}
    \caption{
    \textbf{Top:} synthetic off-axis coronagraphic PSF injected into empty model frames at the position of CC1, illustrating the expected morphology of a point source after two-roll ADI. \textbf{Bottom:} individual roll subtractions of the actual HD~97048 F200W observations at the CC1 location, showing positive residuals accompanied by negative side lobes at the expected angular offsets, and the final ADI image in the third column. 
    All panels are north-up, east-left, and on the same spatial scale.}
    \label{fig:two rolls and injection}
\end{figure*}

\begin{figure*}[h]%
    \centering
    \includegraphics[width=\textwidth]{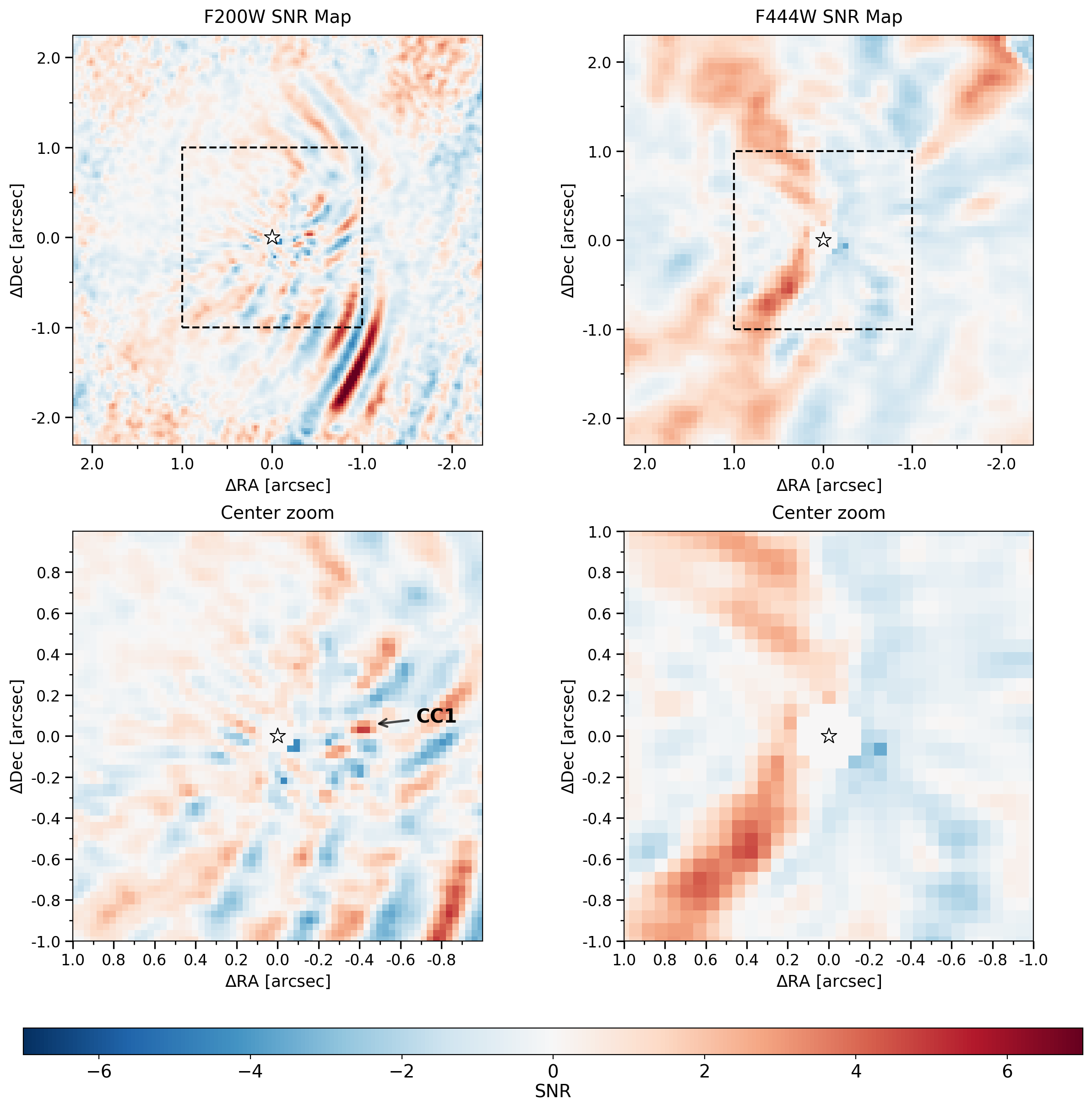}
    \caption{SNR maps of the F200W and F444W ADI residuals. The bottom panels show the inner \(1''\), including the location of CC1.}
    \label{fig:SNR}
\end{figure*}

\begin{figure*}[ht]%
    \centering
    \includegraphics[width=\textwidth]{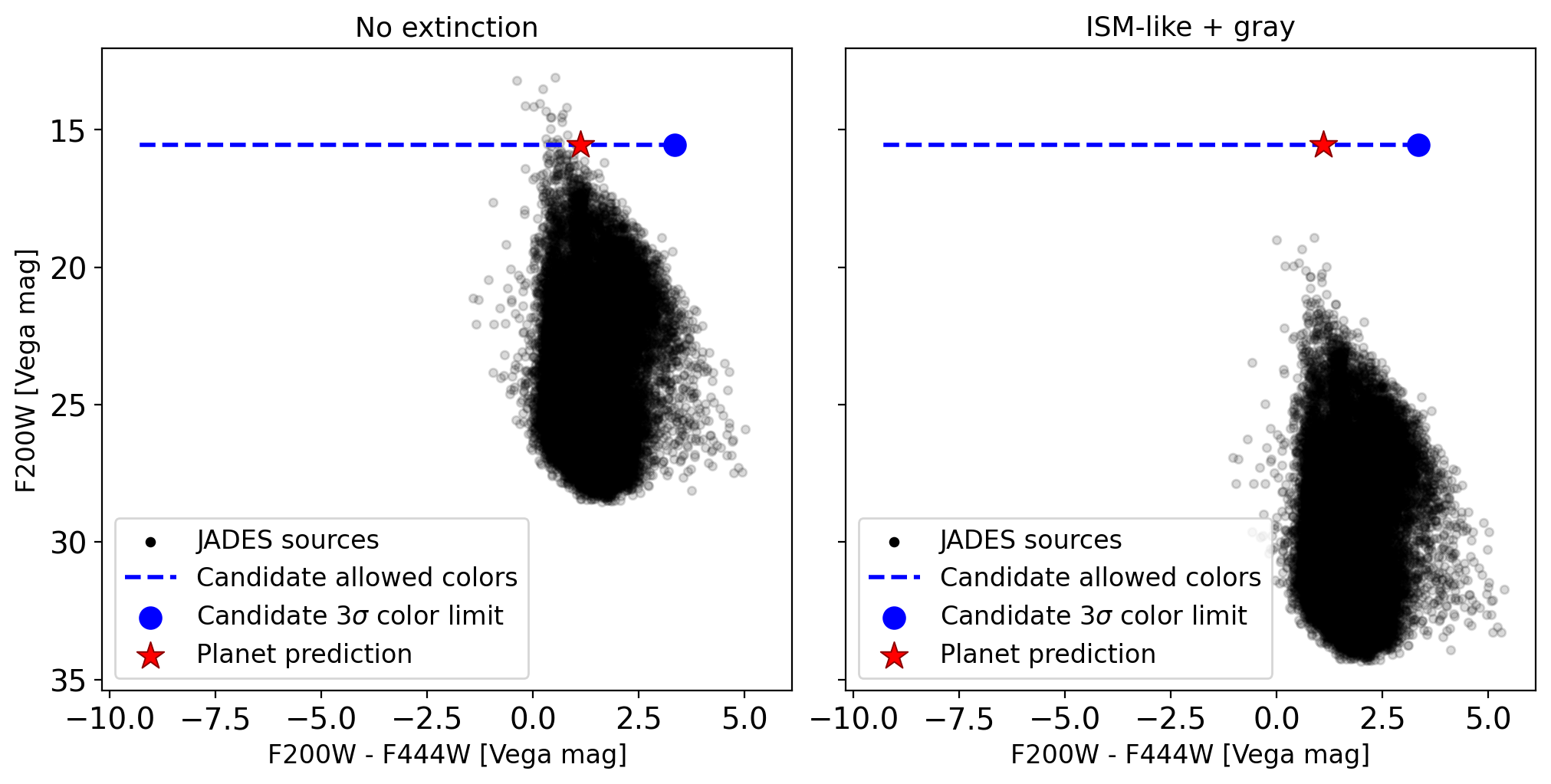}
    \caption{
    Color--magnitude comparison of CC1 with JADES DR5 background sources showing both with and without extinction. The F200W detection fixes CC1's magnitude, while the F444W non-detection provides a $3\sigma$ upper limit on its F200W--F444W color, shown by the blue marker and dashed line. The red star shows the color predicted for the planet model. The \textbf{left} panel shows the color comparison with no extinction correction, and the \textbf{right} panel applies the \(A_V+A_{\rm gray}\) extinction prescription of \citet{Cugno2025}, consistent with that adopted in CC1 (using the full disk column for background sources rather than the half-column assumed for CC1).
    Only 23 JADES sources satisfy the F200W lower limit and F444W upper limit without extinction, and none are consistent after applying the full disk extinction.}
    \label{fig:JADES}
\end{figure*}

\begin{figure*}[ht]%
    \centering
    \includegraphics[width=0.6\textwidth]{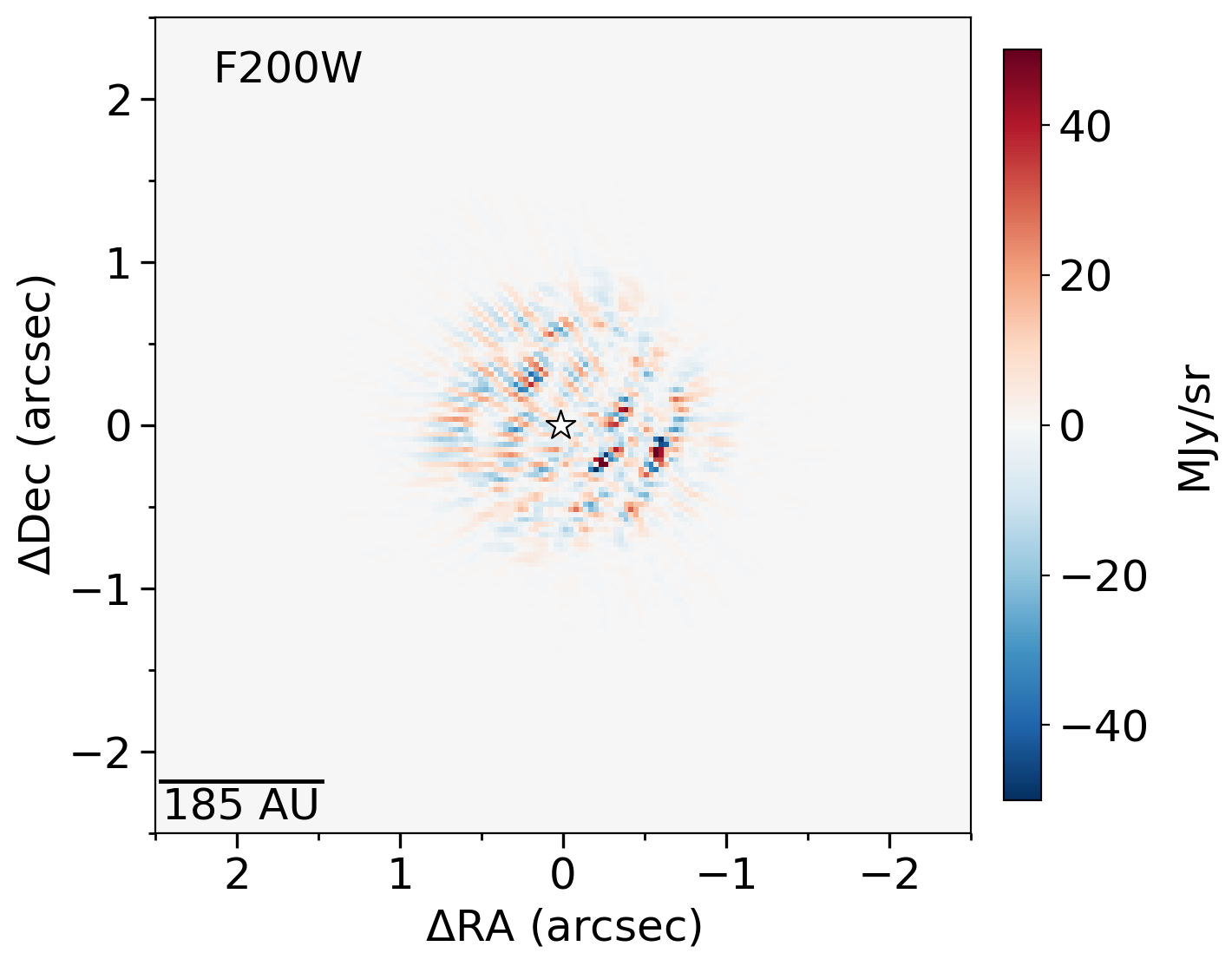}
    \caption{Mock two-roll ADI experiment using STPSFs with a 0.1-pixel offset between the roll images. No companion is injected; all companion-like residuals are therefore artificial and arise from misregistered PSF satellite spots. This illustrates how small inter-roll registration errors can mimic point sources.}
    \label{fig:mock ADI}
\end{figure*}

In the top row of Figure~\ref{fig:two rolls and injection}, we inject a synthetic off-axis coronagraphic PSF at CC1's position into otherwise empty two-roll ADI frames to illustrate the expected residual morphology of a point source.
In the bottom row, we show the corresponding ADI subtraction of the actual F200W data for each roll separately. Positive signal is present at CC1's position in both rolls, accompanied by a negative side lobe at the expected $10\degree$ offset.
Figure~\ref{fig:SNR} presents SNR maps for both filters, with the bottom panels highlighting the inner $1\arcsec$ disk region containing CC1. Figure~\ref{fig:JADES} compares CC1 with JADES DR5 background objects in color--magnitude space, showing that a small fraction of background sources are consistent with CC1 in color–magnitude space without extinction, and none are consistent when disk extinction is applied. Figure~\ref{fig:mock ADI} demonstrates how small inter-roll centering offsets can produce companion-like residuals in the PSF region.


\section{Cold-start Detection Limits}
\begin{figure*}[h]%
    \centering
    \includegraphics[width=0.9\textwidth]{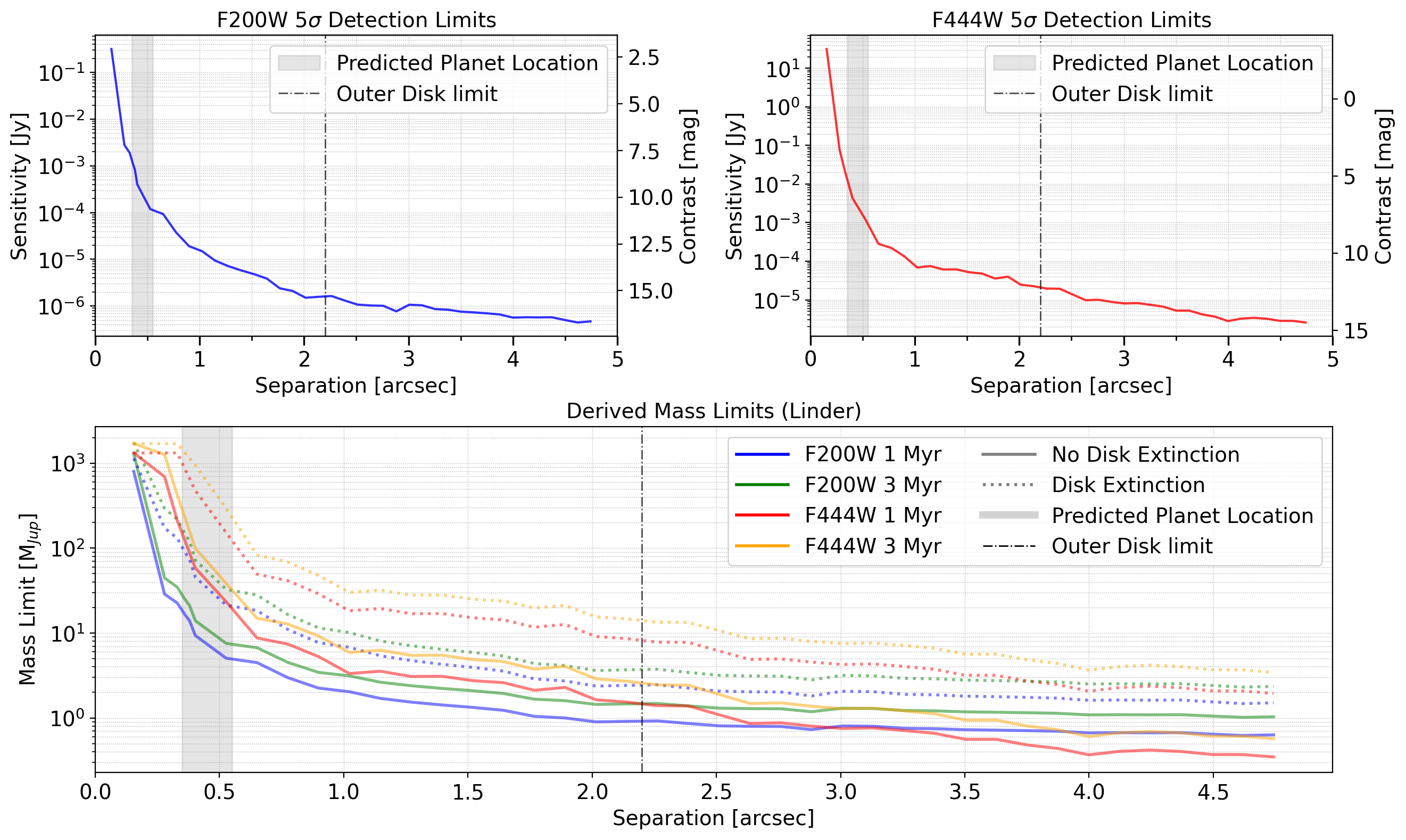}
    \caption{
    $5\sigma$ detection limits using the Linder cold-start evolutionary tracks. 
    The flux and contrast limits in the top row are identical to those in Figure~\ref{fig:contrast}; only the conversion to planet mass changes with the adopted evolutionary model.}
    \label{fig:contrast_linder}
\end{figure*}

Figure~\ref{fig:contrast_linder} shows the planet-mass limits derived using the core-accretion-based evolutionary models of \citet{Linder2019}. These models predict fainter planets than the AMES-Cond models and therefore yield more conservative mass limits. We include them to illustrate the model dependence of the mass conversion.

\section{Additional CC1 Information}
\begin{figure*}[h]%
    \centering
    \includegraphics[width=0.9\textwidth]{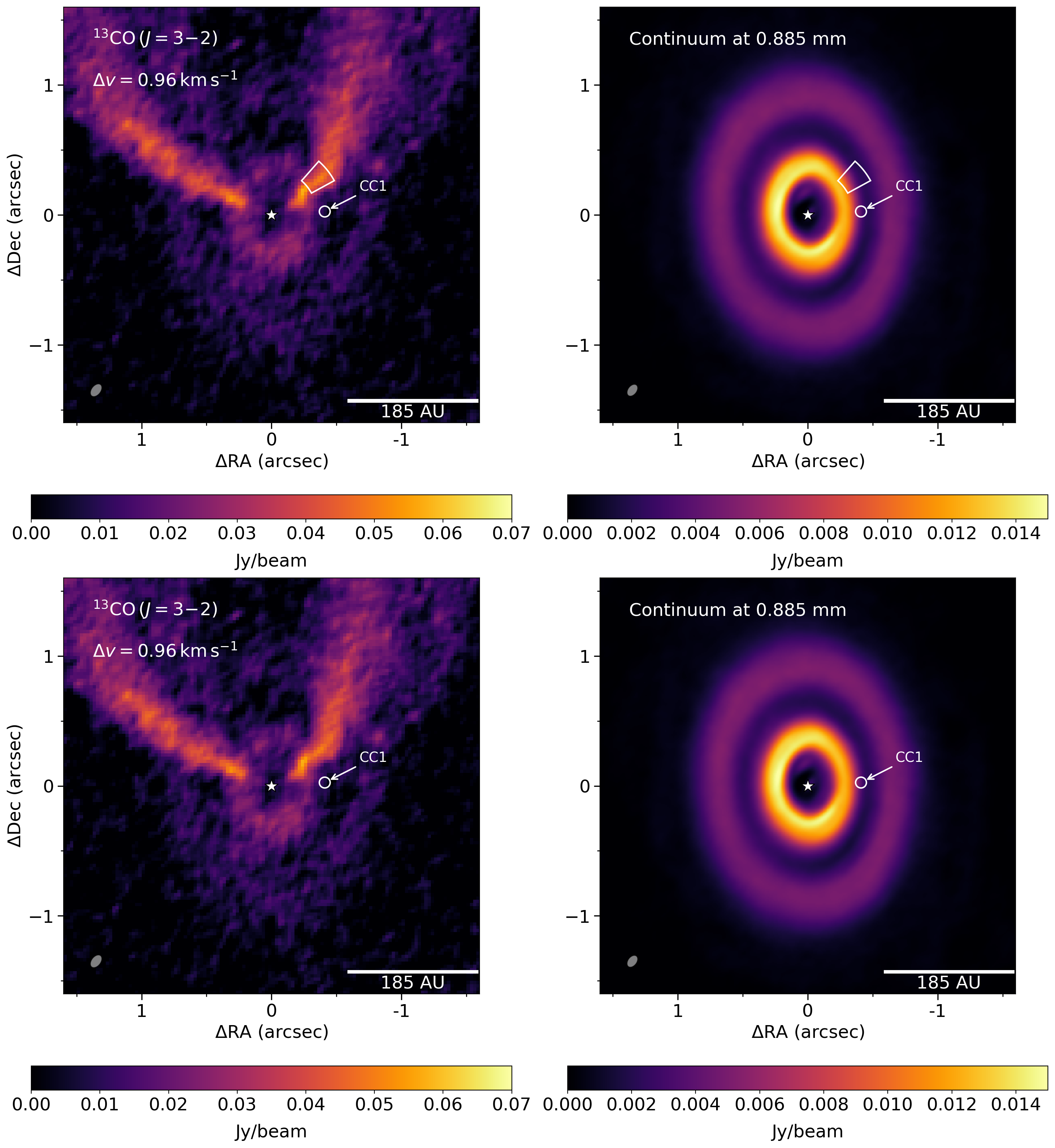}
    \caption{This shows the same ALMA images as in Figure~\ref{fig:ALMA} but with CC1's location marked in all panels and the \citet{Pinte2019} planet location (adjusted for Keplerian rotation) marked in the top panels as well.}
    \label{fig:alma location with cc1}
\end{figure*}

In Figure~\ref{fig:alma location with cc1} we showcase the location of CC1 relative to the ALMA velocity kink as well as the location within the ALMA disk gap. We mark CC1's location both on its own and in relation to the \citet{Pinte2019} predicted kink-planet location.

\bibliography{MullinHD97048}{}

@ARTICLE{Bollati2021,
       author = {{Bollati}, Francesco and {Lodato}, Giuseppe and {Price}, Daniel J. and {Pinte}, Christophe},
        title = "{The theory of kinks - I. A semi-analytic model of velocity perturbations due to planet-disc interaction}",
      journal = {\mnras},
         year = 2021,
        month = jul,
       volume = {504},
       number = {4},
        pages = {5444-5454},
          doi = {10.1093/mnras/stab1145},
archivePrefix = {arXiv},
       eprint = {2103.00016},
 primaryClass = {astro-ph.EP},
       adsurl = {https://ui.adsabs.harvard.edu/abs/2021MNRAS.504.5444B}
}

@ARTICLE{Speedie2022spiral,
       author = {{Speedie}, Jessica and {Booth}, Richard A. and {Dong}, Ruobing},
        title = "{Observing Planet-driven Dust Spirals with ALMA}",
      journal = {\apj},
         year = 2022,
        month = may,
       volume = {930},
       number = {1},
          eid = {40},
        pages = {40},
          doi = {10.3847/1538-4357/ac5cc0},
archivePrefix = {arXiv},
       eprint = {2203.00692},
 primaryClass = {astro-ph.EP},
       adsurl = {https://ui.adsabs.harvard.edu/abs/2022ApJ...930...40S}
}

@ARTICLE{Speedie2022,
       author = {{Speedie}, Jessica and {Dong}, Ruobing},
        title = "{Testing Velocity Kinks as a Planet Detection Method: Do Velocity Kinks in Surface Gas Emission Trace Planetary Spiral Wakes in the Midplane Continuum?}",
      journal = {\apjl},
         year = 2022,
        month = dec,
       volume = {940},
       number = {2},
          eid = {L43},
        pages = {L43},
          doi = {10.3847/2041-8213/aca074},
archivePrefix = {arXiv},
       eprint = {2211.05757},
 primaryClass = {astro-ph.EP},
       adsurl = {https://ui.adsabs.harvard.edu/abs/2022ApJ...940L..43S}
}

@ARTICLE{Pinte2019,
       author = {{Pinte}, C. and {van der Plas}, G. and {M{\'e}nard}, F. and {Price}, D.~J. and {Christiaens}, V. and {Hill}, T. and {Mentiplay}, D. and {Ginski}, C. and {Choquet}, E. and {Boehler}, Y. and {Duch{\^e}ne}, G. and {Perez}, S. and {Casassus}, S.},
        title = "{Kinematic detection of a planet carving a gap in a protoplanetary disk}",
      journal = {Nature Astronomy},
         year = 2019,
        month = aug,
       volume = {3},
        pages = {1109-1114},
          doi = {10.1038/s41550-019-0852-6},
archivePrefix = {arXiv},
       eprint = {1907.02538},
 primaryClass = {astro-ph.SR},
       adsurl = {https://ui.adsabs.harvard.edu/abs/2019NatAs...3.1109P}
}

@software{Wang2015,
       author = {{Wang}, Jason J. and {Ruffio}, Jean-Baptise and {De Rosa}, Robert J. and {Aguilar}, Jonathan and {Wolff}, Schuyler G. and {Pueyo}, Laurent},
        title = "{pyKLIP: PSF Subtraction for Exoplanets and Disks}",
 howpublished = {Astrophysics Source Code Library, record ascl:1506.001},
         year = 2015,
        month = jun,
          eid = {ascl:1506.001},
archivePrefix = {ascl},
       eprint = {1506.001},
       adsurl = {https://ui.adsabs.harvard.edu/abs/2015ascl.soft06001W}
}

@INPROCEEDINGS{Kammerer2022,
       author = {{Kammerer}, Jens and {Girard}, Julien and {Carter}, Aarynn L. and {Perrin}, Marshall D. and {Cooper}, Rachel and {Thatte}, Deepashri and {Vandal}, Thomas and {Leisenring}, Jarron and {Wang}, Jason and {Balmer}, William O. and {Sivaramakrishnan}, Anand and {Pueyo}, Laurent and {Ward-Duong}, Kimberly and {Sunnquist}, Ben and {Adams Redai}, J{\'e}a.},
        title = "{Performance of near-infrared high-contrast imaging methods with JWST from commissioning}",
    booktitle = {Space Telescopes and Instrumentation 2022: Optical, Infrared, and Millimeter Wave},
         year = 2022,
       editor = {{Coyle}, Laura E. and {Matsuura}, Shuji and {Perrin}, Marshall D.},
       series = {Society of Photo-Optical Instrumentation Engineers (SPIE) Conference Series},
       volume = {12180},
        month = aug,
          eid = {121803N},
        pages = {121803N},
          doi = {10.1117/12.2628865},
archivePrefix = {arXiv},
       eprint = {2208.00996},
 primaryClass = {astro-ph.EP},
       adsurl = {https://ui.adsabs.harvard.edu/abs/2022SPIE12180E..3NK}
}

@ARTICLE{Carter2023,
       author = {{Carter}, Aarynn L. and {Hinkley}, Sasha and {Kammerer}, Jens and {Skemer}, Andrew and {Biller}, Beth A. and {Leisenring}, Jarron M. and {Millar-Blanchaer}, Maxwell A. and {Petrus}, Simon and {Stone}, Jordan M. and {Ward-Duong}, Kimberly and {Wang}, Jason J. and {Girard}, Julien H. and {Hines}, Dean C. and {Perrin}, Marshall D. and {Pueyo}, Laurent and {Balmer}, William O. and {Bonavita}, Mariangela and {Bonnefoy}, Mickael and {Chauvin}, Gael and {Choquet}, Elodie and {Christiaens}, Valentin and {Danielski}, Camilla and {Kennedy}, Grant M. and {Matthews}, Elisabeth C. and {Miles}, Brittany E. and {Patapis}, Polychronis and {Ray}, Shrishmoy and {Rickman}, Emily and {Sallum}, Steph and {Stapelfeldt}, Karl R. and {Whiteford}, Niall and {Zhou}, Yifan and {Absil}, Olivier and {Boccaletti}, Anthony and {Booth}, Mark and {Bowler}, Brendan P. and {Chen}, Christine H. and {Currie}, Thayne and {Fortney}, Jonathan J. and {Grady}, Carol A. and {Greebaum}, Alexandra Z. and {Henning}, Thomas and {Hoch}, Kielan K.~W. and {Janson}, Markus and {Kalas}, Paul and {Kenworthy}, Matthew A. and {Kervella}, Pierre and {Kraus}, Adam L. and {Lagage}, Pierre-Olivier and {Liu}, Michael C. and {Macintosh}, Bruce and {Marino}, Sebastian and {Marley}, Mark S. and {Marois}, Christian and {Matthews}, Brenda C. and {Mawet}, Dimitri and {McElwain}, Michael W. and {Metchev}, Stanimir and {Meyer}, Michael R. and {Molliere}, Paul and {Moran}, Sarah E. and {Morley}, Caroline V. and {Mukherjee}, Sagnick and {Pantin}, Eric and {Quirrenbach}, Andreas and {Rebollido}, Isabel and {Ren}, Bin B. and {Schneider}, Glenn and {Vasist}, Malavika and {Worthen}, Kadin and {Wyatt}, Mark C. and {Briesemeister}, Zackery W. and {Bryan}, Marta L. and {Calissendorff}, Per and {Cantalloube}, Faustine and {Cugno}, Gabriele and {De Furio}, Matthew and {Dupuy}, Trent J. and {Factor}, Samuel M. and {Faherty}, Jacqueline K. and {Fitzgerald}, Michael P. and {Franson}, Kyle and {Gonzales}, Eileen C. and {Hood}, Callie E. and {Howe}, Alex R. and {Kuzuhara}, Masayuki and {Lagrange}, Anne-Marie and {Lawson}, Kellen and {Lazzoni}, Cecilia and {Lew}, Ben W.~P. and {Liu}, Pengyu and {Llop-Sayson}, Jorge and {Lloyd}, James P. and {Martinez}, Raquel A. and {Mazoyer}, Johan and {Palma-Bifani}, Paulina and {Quanz}, Sascha P. and {Redai}, Jea Adams and {Samland}, Matthias and {Schlieder}, Joshua E. and {Tamura}, Motohide and {Tan}, Xianyu and {Uyama}, Taichi and {Vigan}, Arthur and {Vos}, Johanna M. and {Wagner}, Kevin and {Wolff}, Schuyler G. and {Ygouf}, Marie and {Zhang}, Xi and {Zhang}, Keming and {Zhang}, Zhoujian},
        title = "{The JWST Early Release Science Program for Direct Observations of Exoplanetary Systems I: High-contrast Imaging of the Exoplanet HIP 65426 b from 2 to 16 {\ensuremath{\mu}}m}",
      journal = {\apjl},
         year = 2023,
        month = jul,
       volume = {951},
       number = {1},
          eid = {L20},
        pages = {L20},
          doi = {10.3847/2041-8213/acd93e},
archivePrefix = {arXiv},
       eprint = {2208.14990},
 primaryClass = {astro-ph.EP},
       adsurl = {https://ui.adsabs.harvard.edu/abs/2023ApJ...951L..20C}
}

@INPROCEEDINGS{Perrin2014,
       author = {{Perrin}, Marshall D. and {Sivaramakrishnan}, Anand and {Lajoie}, Charles-Philippe and {Elliott}, Erin and {Pueyo}, Laurent and {Ravindranath}, Swara and {Albert}, Lo{\"\i}c.},
        title = "{Updated point spread function simulations for JWST with WebbPSF}",
    booktitle = {Space Telescopes and Instrumentation 2014: Optical, Infrared, and Millimeter Wave},
         year = 2014,
       editor = {{Oschmann}, Jacobus M., Jr. and {Clampin}, Mark and {Fazio}, Giovanni G. and {MacEwen}, Howard A.},
       series = {Society of Photo-Optical Instrumentation Engineers (SPIE) Conference Series},
       volume = {9143},
        month = aug,
          eid = {91433X},
        pages = {91433X},
          doi = {10.1117/12.2056689},
       adsurl = {https://ui.adsabs.harvard.edu/abs/2014SPIE.9143E..3XP}
}

@INPROCEEDINGS{Brasseur2020,
       author = {{Brasseur}, C.~E. and {Rogers}, Tony and {Donaldson}, Tom and {Tollerud}, Erik and {Smith}, Arfon and {Phillip}, Carlita},
        title = "{The MAST API: Accessing Space Telescope Data Programmatically}",
    booktitle = {Astronomical Data Analysis Software and Systems XXVII},
         year = 2020,
       editor = {{Ballester}, Pascal and {Ibsen}, Jorge and {Solar}, Mauricio and {Shortridge}, Keith},
       series = {Astronomical Society of the Pacific Conference Series},
       volume = {522},
        month = apr,
        pages = {97},
       adsurl = {https://ui.adsabs.harvard.edu/abs/2020ASPC..522...97B}
}

@ARTICLE{Mawet2014,
       author = {{Mawet}, D. and {Milli}, J. and {Wahhaj}, Z. and {Pelat}, D. and {Absil}, O. and {Delacroix}, C. and {Boccaletti}, A. and {Kasper}, M. and {Kenworthy}, M. and {Marois}, C. and {Mennesson}, B. and {Pueyo}, L.},
        title = "{Fundamental Limitations of High Contrast Imaging Set by Small Sample Statistics}",
      journal = {\apj},
         year = 2014,
        month = sep,
       volume = {792},
       number = {2},
          eid = {97},
        pages = {97},
          doi = {10.1088/0004-637X/792/2/97},
archivePrefix = {arXiv},
       eprint = {1407.2247},
 primaryClass = {astro-ph.IM},
       adsurl = {https://ui.adsabs.harvard.edu/abs/2014ApJ...792...97M}
}

@ARTICLE{Ginski2016,
       author = {{Ginski}, C. and {Stolker}, T. and {Pinilla}, P. and {Dominik}, C. and {Boccaletti}, A. and {de Boer}, J. and {Benisty}, M. and {Biller}, B. and {Feldt}, M. and {Garufi}, A. and {Keller}, C.~U. and {Kenworthy}, M. and {Maire}, A.~L. and {M{\'e}nard}, F. and {Mesa}, D. and {Milli}, J. and {Min}, M. and {Pinte}, C. and {Quanz}, S.~P. and {van Boekel}, R. and {Bonnefoy}, M. and {Chauvin}, G. and {Desidera}, S. and {Gratton}, R. and {Girard}, J.~H.~V. and {Keppler}, M. and {Kopytova}, T. and {Lagrange}, A.-M. and {Langlois}, M. and {Rouan}, D. and {Vigan}, A.},
        title = "{Direct detection of scattered light gaps in the transitional disk around HD 97048 with VLT/SPHERE}",
      journal = {\aap},
         year = 2016,
        month = nov,
       volume = {595},
          eid = {A112},
        pages = {A112},
          doi = {10.1051/0004-6361/201629265},
archivePrefix = {arXiv},
       eprint = {1609.04027},
 primaryClass = {astro-ph.EP},
       adsurl = {https://ui.adsabs.harvard.edu/abs/2016A&A...595A.112G}
}

@ARTICLE{Doucet2007,
       author = {{Doucet}, C. and {Habart}, E. and {Pantin}, E. and {Dullemond}, C. and {Lagage}, P.~O. and {Pinte}, C. and {Duch{\^e}ne}, G. and {M{\'e}nard}, F.},
        title = "{HD 97048: a closer look at the disk}",
      journal = {\aap},
         year = 2007,
        month = aug,
       volume = {470},
       number = {2},
        pages = {625-631},
          doi = {10.1051/0004-6361:20066610},
       adsurl = {https://ui.adsabs.harvard.edu/abs/2007A&A...470..625D}
}

@ARTICLE{cugno2025,
       author = {{Cugno}, Gabriele and {Facchini}, Stefano and {Alarcon}, Felipe and {Bae}, Jaehan and {Benisty}, Myriam and {Eilers}, Anna-Christina and {Leung}, Gene C.~K. and {Meyer}, Michael and {Pueyo}, Laurent and {Teague}, Richard and {Bergin}, Edwin and {Girard}, Julien and {Helled}, Ravit and {Huang}, Jane and {Leisenring}, Jarron},
        title = "{Direct Measurement of Extinction in a Planet-hosting Gap}",
      journal = {\aj},
         year = 2025,
        month = dec,
       volume = {170},
       number = {6},
          eid = {317},
        pages = {317},
          doi = {10.3847/1538-3881/ae0acd},
archivePrefix = {arXiv},
       eprint = {2509.26617},
 primaryClass = {astro-ph.EP},
       adsurl = {https://ui.adsabs.harvard.edu/abs/2025AJ....170..317C}
}

@ARTICLE{Cardelli1989,
       author = {{Cardelli}, Jason A. and {Clayton}, Geoffrey C. and {Mathis}, John S.},
        title = "{The Relationship between Infrared, Optical, and Ultraviolet Extinction}",
      journal = {\apj},
         year = 1989,
        month = oct,
       volume = {345},
        pages = {245},
          doi = {10.1086/167900},
       adsurl = {https://ui.adsabs.harvard.edu/abs/1989ApJ...345..245C}
}

@ARTICLE{Marois2006,
       author = {{Marois}, Christian and {Lafreni{\`e}re}, David and {Doyon}, Ren{\'e} and {Macintosh}, Bruce and {Nadeau}, Daniel},
        title = "{Angular Differential Imaging: A Powerful High-Contrast Imaging Technique}",
      journal = {\apj},
         year = 2006,
        month = apr,
       volume = {641},
       number = {1},
        pages = {556-564},
          doi = {10.1086/500401},
archivePrefix = {arXiv},
       eprint = {astro-ph/0512335},
 primaryClass = {astro-ph},
       adsurl = {https://ui.adsabs.harvard.edu/abs/2006ApJ...641..556M}
}

@ARTICLE{schneider2005,
       author = {{Schneider}, Glenn and {Silverstone}, Murray D. and {Hines}, Dean C.},
        title = "{Discovery of a Nearly Edge-on Disk around HD 32297}",
      journal = {\apjl},
         year = 2005,
        month = aug,
       volume = {629},
       number = {2},
        pages = {L117-L120},
          doi = {10.1086/452631},
archivePrefix = {arXiv},
       eprint = {astro-ph/0507355},
 primaryClass = {astro-ph},
       adsurl = {https://ui.adsabs.harvard.edu/abs/2005ApJ...629L.117S}
}

@ARTICLE{Linder2019,
       author = {{Linder}, Esther F. and {Mordasini}, Christoph and {Molli{\`e}re}, Paul and {Marleau}, Gabriel-Dominique and {Malik}, Matej and {Quanz}, Sascha P. and {Meyer}, Michael R.},
        title = "{Evolutionary models of cold and low-mass planets: cooling curves, magnitudes, and detectability}",
      journal = {\aap},
         year = 2019,
        month = mar,
       volume = {623},
          eid = {A85},
        pages = {A85},
          doi = {10.1051/0004-6361/201833873},
archivePrefix = {arXiv},
       eprint = {1812.02027},
 primaryClass = {astro-ph.EP},
       adsurl = {https://ui.adsabs.harvard.edu/abs/2019A&A...623A..85L}
}

@ARTICLE{Mullin2026,
       author = {{Mullin}, Camryn and {Lucas}, Miles and {Dong}, Ruobing and {Hashimoto}, Jun and {Jiang}, Haochang and {Johnstone}, Doug and {Lawson}, Kellen and {Brittain}, Sean and {Guyon}, Olivier and {Kudo}, Tomoyuki and {Lozi}, Julien and {Najita}, Joan and {Sun}, He and {Tamura}, Motohide and {Wagner}, Kevin},
        title = "{Time-variable Scattered Light in Herbig Disks Observed with Subaru/SCExAO}",
      journal = {\aj},
         year = 2026,
        month = apr,
       volume = {171},
       number = {4},
          eid = {241},
        pages = {241},
          doi = {10.3847/1538-3881/ae473d},
archivePrefix = {arXiv},
       eprint = {2602.20346},
 primaryClass = {astro-ph.EP},
       adsurl = {https://ui.adsabs.harvard.edu/abs/2026AJ....171..241M}
}

@ARTICLE{Maaskant2013,
       author = {{Maaskant}, K.~M. and {Honda}, M. and {Waters}, L.~B.~F.~M. and {Tielens}, A.~G.~G.~M. and {Dominik}, C. and {Min}, M. and {Verhoeff}, A. and {Meeus}, G. and {van den Ancker}, M.~E.},
        title = "{Identifying gaps in flaring Herbig Ae/Be disks using spatially resolved mid-infrared imaging. Are all group I disks transitional?}",
      journal = {\aap},
         year = 2013,
        month = jul,
       volume = {555},
          eid = {A64},
        pages = {A64},
          doi = {10.1051/0004-6361/201321300},
archivePrefix = {arXiv},
       eprint = {1305.3138},
 primaryClass = {astro-ph.SR},
       adsurl = {https://ui.adsabs.harvard.edu/abs/2013A&A...555A..64M}
}

@ARTICLE{Ginski2024,
       author = {{Ginski}, C. and {Garufi}, A. and {Benisty}, M. and {Tazaki}, R. and {Dominik}, C. and {Ribas}, {\'A}. and {Engler}, N. and {Birnstiel}, T. and {Chauvin}, G. and {Columba}, G. and {Facchini}, S. and {Goncharov}, A. and {Hagelberg}, J. and {Henning}, T. and {Hogerheijde}, M. and {van Holstein}, R.~G. and {Huang}, J. and {Muto}, T. and {Pinilla}, P. and {Kanagawa}, K. and {Kim}, S. and {Kurtovic}, N. and {Langlois}, M. and {Manara}, C. and {Milli}, J. and {Momose}, M. and {Orihara}, R. and {Pawellek}, N. and {Pinte}, C. and {Rab}, C. and {Schmidt}, T.~O.~B. and {Snik}, F. and {Wahhaj}, Z. and {Williams}, J. and {Zurlo}, A.},
        title = "{The SPHERE view of the Chamaeleon I star-forming region. The full census of planet-forming disks with GTO and DESTINYS programs}",
      journal = {\aap},
         year = 2024,
        month = may,
       volume = {685},
          eid = {A52},
        pages = {A52},
          doi = {10.1051/0004-6361/202244005},
archivePrefix = {arXiv},
       eprint = {2403.02149},
 primaryClass = {astro-ph.GA},
       adsurl = {https://ui.adsabs.harvard.edu/abs/2024A&A...685A..52G}
}

@ARTICLE{Zurlo2020,
       author = {{Zurlo}, A. and {Cugno}, G. and {Montesinos}, M. and {Perez}, S. and {Canovas}, H. and {Casassus}, S. and {Christiaens}, V. and {Cieza}, L. and {Huelamo}, N.},
        title = "{The widest H{\ensuremath{\alpha}} survey of accreting protoplanets around nearby transition disks}",
      journal = {\aap},
         year = 2020,
        month = jan,
       volume = {633},
          eid = {A119},
        pages = {A119},
          doi = {10.1051/0004-6361/201936891},
archivePrefix = {arXiv},
       eprint = {1912.04911},
 primaryClass = {astro-ph.EP},
       adsurl = {https://ui.adsabs.harvard.edu/abs/2020A&A...633A.119Z}
}

@ARTICLE{Baraffe2003,
       author = {{Baraffe}, I. and {Chabrier}, G. and {Barman}, T.~S. and {Allard}, F. and {Hauschildt}, P.~H.},
        title = "{Evolutionary models for cool brown dwarfs and extrasolar giant planets. The case of HD 209458}",
      journal = {\aap},
         year = 2003,
        month = may,
       volume = {402},
        pages = {701-712},
          doi = {10.1051/0004-6361:20030252},
archivePrefix = {arXiv},
       eprint = {astro-ph/0302293},
 primaryClass = {astro-ph},
       adsurl = {https://ui.adsabs.harvard.edu/abs/2003A&A...402..701B}
}

@ARTICLE{Pinte2020,
       author = {{Pinte}, C. and {Price}, D.~J. and {M{\'e}nard}, F. and {Duch{\^e}ne}, G. and {Christiaens}, V. and {Andrews}, S.~M. and {Huang}, J. and {Hill}, T. and {van der Plas}, G. and {Perez}, L.~M. and {Isella}, A. and {Boehler}, Y. and {Dent}, W.~R.~F. and {Mentiplay}, D. and {Loomis}, R.~A.},
        title = "{Nine Localized Deviations from Keplerian Rotation in the DSHARP Circumstellar Disks: Kinematic Evidence for Protoplanets Carving the Gaps}",
      journal = {\apjl},
         year = 2020,
        month = feb,
       volume = {890},
       number = {1},
          eid = {L9},
        pages = {L9},
          doi = {10.3847/2041-8213/ab6dda},
archivePrefix = {arXiv},
       eprint = {2001.07720},
 primaryClass = {astro-ph.SR},
       adsurl = {https://ui.adsabs.harvard.edu/abs/2020ApJ...890L...9P}
}

@ARTICLE{uyama2025,
       author = {{Uyama}, Taichi and {Ricci}, Luca and {Ygouf}, Marie and {Andrews}, Sean and {Gallagher}, Sara and {Huang}, Jane and {Isella}, Andrea and {Mawet}, Dimitri and {P{\'e}rez}, Laura M. and {Robberto}, Massimo and {Ruane}, Garreth and {Zhang}, Shangjia and {Zhu}, Zhaohuan},
        title = "{JWST/NIRCam Coronagraphic Search for Hidden Planets in the HD 163296 Protoplanetary Disk}",
      journal = {\aj},
         year = 2025,
        month = jun,
       volume = {169},
       number = {6},
          eid = {287},
        pages = {287},
          doi = {10.3847/1538-3881/adc601},
archivePrefix = {arXiv},
       eprint = {2503.20132},
 primaryClass = {astro-ph.EP},
       adsurl = {https://ui.adsabs.harvard.edu/abs/2025AJ....169..287U}
}

@ARTICLE{Pinte2023,
       author = {{Pinte}, C. and {Hammond}, I. and {Price}, D.~J. and {Christiaens}, V. and {Andrews}, S.~M. and {Chauvin}, G. and {P{\'e}rez}, L.~M. and {Jorquera}, S. and {Garg}, H. and {Norfolk}, B.~J. and {Calcino}, J. and {Bonnefoy}, M.},
        title = "{Kinematic and thermal signatures of the directly imaged protoplanet candidate around Elias 2-24}",
      journal = {\mnras},
         year = 2023,
        month = nov,
       volume = {526},
       number = {1},
        pages = {L41-L46},
          doi = {10.1093/mnrasl/slad010},
archivePrefix = {arXiv},
       eprint = {2301.08759},
 primaryClass = {astro-ph.EP},
       adsurl = {https://ui.adsabs.harvard.edu/abs/2023MNRAS.526L..41P}
}

@ARTICLE{Pinte2018,
       author = {{Pinte}, C. and {M{\'e}nard}, F. and {Duch{\^e}ne}, G. and {Hill}, T. and {Dent}, W.~R.~F. and {Woitke}, P. and {Maret}, S. and {van der Plas}, G. and {Hales}, A. and {Kamp}, I. and {Thi}, W.~F. and {de Gregorio-Monsalvo}, I. and {Rab}, C. and {Quanz}, S.~P. and {Avenhaus}, H. and {Carmona}, A. and {Casassus}, S.},
        title = "{Direct mapping of the temperature and velocity gradients in discs. Imaging the vertical CO snow line around IM Lupi}",
      journal = {\aap},
         year = 2018,
        month = jan,
       volume = {609},
          eid = {A47},
        pages = {A47},
          doi = {10.1051/0004-6361/201731377},
archivePrefix = {arXiv},
       eprint = {1710.06450},
 primaryClass = {astro-ph.SR},
       adsurl = {https://ui.adsabs.harvard.edu/abs/2018A&A...609A..47P}
}

@ARTICLE{Bae2022,
       author = {{Bae}, Jaehan and {Teague}, Richard and {Andrews}, Sean M. and {Benisty}, Myriam and {Facchini}, Stefano and {Galloway-Sprietsma}, Maria and {Loomis}, Ryan A. and {Aikawa}, Yuri and {Alarc{\'o}n}, Felipe and {Bergin}, Edwin and {Bergner}, Jennifer B. and {Booth}, Alice S. and {Cataldi}, Gianni and {Cleeves}, L. Ilsedore and {Czekala}, Ian and {Guzm{\'a}n}, Viviana V. and {Huang}, Jane and {Ilee}, John D. and {Kurtovic}, Nicolas T. and {Law}, Charles J. and {Le Gal}, Romane and {Liu}, Yao and {Long}, Feng and {M{\'e}nard}, Fran{\c{c}}ois and {{\"O}berg}, Karin I. and {P{\'e}rez}, Laura M. and {Qi}, Chunhua and {Schwarz}, Kamber R. and {Sierra}, Anibal and {Walsh}, Catherine and {Wilner}, David J. and {Zhang}, Ke},
        title = "{Molecules with ALMA at Planet-forming Scales (MAPS): A Circumplanetary Disk Candidate in Molecular-line Emission in the AS 209 Disk}",
      journal = {\apjl},
         year = 2022,
        month = aug,
       volume = {934},
       number = {2},
          eid = {L20},
        pages = {L20},
          doi = {10.3847/2041-8213/ac7fa3},
archivePrefix = {arXiv},
       eprint = {2207.05923},
 primaryClass = {astro-ph.EP},
       adsurl = {https://ui.adsabs.harvard.edu/abs/2022ApJ...934L..20B}
}

@ARTICLE{Fedele2023,
       author = {{Fedele}, D. and {Bollati}, F. and {Lodato}, G.},
        title = "{Kinematics signature of a giant planet in the disk of AS 209}",
      journal = {\aap},
         year = 2023,
        month = apr,
       volume = {672},
          eid = {A125},
        pages = {A125},
          doi = {10.1051/0004-6361/202244486},
archivePrefix = {arXiv},
       eprint = {2302.11028},
 primaryClass = {astro-ph.EP},
       adsurl = {https://ui.adsabs.harvard.edu/abs/2023A&A...672A.125F}
}

@ARTICLE{Pinte2025,
       author = {{Pinte}, Christophe and {Ilee}, John D. and {Huang}, Jane and {Benisty}, Myriam and {Facchini}, Stefano and {Fukagawa}, Misato and {Teague}, Richard and {Bae}, Jaehan and {Barraza-Alfaro}, Marcelo and {Cataldi}, Gianni and {Cuello}, Nicol{\'a}s and {Curone}, Pietro and {Czekala}, Ian and {Fasano}, Daniele and {Flock}, Mario and {Galloway-Sprietsma}, Maria and {Garg}, Himanshi and {Hall}, Cassandra and {Hammond}, Iain and {Hardiman}, Caitlyn and {Hilder}, Thomas and {Izquierdo}, Andr{\'e}s F. and {Kanagawa}, Kazuhiro and {Lesur}, Geoffroy and {Lodato}, Giuseppe and {Longarini}, Cristiano and {Loomis}, Ryan A. and {Masset}, Fr{\'e}d{\'e}ric and {Menard}, Francois and {Orihara}, Ryuta and {Price}, Daniel J. and {Rosotti}, Giovanni and {Stadler}, Jochen and {Yen}, Hsi-Wei and {Wafflard-Fernandez}, Gaylor and {Wilner}, David J. and {Winter}, Andrew J. and {W{\"o}lfer}, Lisa and {Yoshida}, Tomohiro C. and {Zawadzki}, Brianna},
        title = "{exoALMA. X. Channel Maps Reveal Complex $^{12}$CO Abundance Distributions and a Variety of Kinematic Structures with Evidence for Embedded Planets}",
      journal = {\apjl},
         year = 2025,
        month = may,
       volume = {984},
       number = {1},
          eid = {L15},
        pages = {L15},
          doi = {10.3847/2041-8213/adc433},
archivePrefix = {arXiv},
       eprint = {2504.18717},
 primaryClass = {astro-ph.EP},
       adsurl = {https://ui.adsabs.harvard.edu/abs/2025ApJ...984L..15P}
}

@INPROCEEDINGS{Bae2023,
       author = {{Bae}, J. and {Isella}, A. and {Zhu}, Z. and {Martin}, R. and {Okuzumi}, S. and {Suriano}, S.},
        title = "{Structured Distributions of Gas and Solids in Protoplanetary Disks}",
    booktitle = {Protostars and Planets VII},
         year = 2023,
       editor = {{Inutsuka}, S. and {Aikawa}, Y. and {Muto}, T. and {Tomida}, K. and {Tamura}, M.},
       series = {Astronomical Society of the Pacific Conference Series},
       volume = {534},
        month = jul,
        pages = {423},
          doi = {10.48550/arXiv.2210.13314},
archivePrefix = {arXiv},
       eprint = {2210.13314},
 primaryClass = {astro-ph.EP},
       adsurl = {https://ui.adsabs.harvard.edu/abs/2023ASPC..534..423B}
}

@ARTICLE{Cugno2023,
       author = {{Cugno}, Gabriele and {Zhou}, Yifan and {Thanathibodee}, Thanawuth and {Calissendorff}, Per and {Meyer}, Michael R. and {Edwards}, Suzan and {Bae}, Jaehan and {Benisty}, Myriam and {Bergin}, Edwin and {De Furio}, Matthew and {Facchini}, Stefano and {Males}, Jared R. and {Close}, Laird M. and {Teague}, Richard D. and {Guyon}, Olivier and {Haffert}, Sebastiaan Y. and {Hedglen}, Alexander D. and {Kautz}, Maggie and {Izquierdo}, Andr{\'e}s and {Long}, Joseph D. and {Lumbres}, Jennifer and {McLeod}, Avalon L. and {Pearce}, Logan A. and {Schatz}, Lauren and {Van Gorkom}, Kyle},
        title = "{MagAO-X and HST High-contrast Imaging of the AS209 Disk at H{\ensuremath{\alpha}}}",
      journal = {\aj},
         year = 2023,
        month = oct,
       volume = {166},
       number = {4},
          eid = {162},
        pages = {162},
          doi = {10.3847/1538-3881/acf375},
archivePrefix = {arXiv},
       eprint = {2308.11714},
 primaryClass = {astro-ph.EP},
       adsurl = {https://ui.adsabs.harvard.edu/abs/2023AJ....166..162C}
}

@ARTICLE{vanderplas2017,
       author = {{van der Plas}, G. and {Wright}, C.~M. and {M{\'e}nard}, F. and {Casassus}, S. and {Canovas}, H. and {Pinte}, C. and {Maddison}, S.~T. and {Maaskant}, K. and {Avenhaus}, H. and {Cieza}, L. and {Perez}, S. and {Ubach}, C.},
        title = "{Cavity and other radial substructures in the disk around HD 97048}",
      journal = {\aap},
         year = 2017,
        month = jan,
       volume = {597},
          eid = {A32},
        pages = {A32},
          doi = {10.1051/0004-6361/201629523},
archivePrefix = {arXiv},
       eprint = {1609.02488},
 primaryClass = {astro-ph.SR},
       adsurl = {https://ui.adsabs.harvard.edu/abs/2017A&A...597A..32V}
}

@software{Leisenring_WebbPSF_Extensions_2025,
author = {Leisenring, Jarron},
doi = {10.5281/zenodo.15033130},
month = mar,
title = {{WebbPSF Extensions}},
url = {https://github.com/JarronL/webbpsf_ext},
version = {v2.0.1},
year = {2025}
}

@ARTICLE{Lawson2023,
       author = {{Lawson}, Kellen and {Schlieder}, Joshua E. and {Leisenring}, Jarron M. and {Bogat}, Ell and {Beichman}, Charles A. and {Bryden}, Geoffrey and {G{\'a}sp{\'a}r}, Andr{\'a}s and {Groff}, Tyler D. and {McElwain}, Michael W. and {Meyer}, Michael R. and {Barclay}, Thomas and {Calissendorff}, Per and {De Furio}, Matthew and {Ygouf}, Marie and {Boccaletti}, Anthony and {Greene}, Thomas P. and {Krist}, John and {Plavchan}, Peter and {Rieke}, Marcia J. and {Roellig}, Thomas L. and {Stansberry}, John and {Wisniewski}, John P. and {Young}, Erick T.},
        title = "{JWST/NIRCam Coronagraphy of the Young Planet-hosting Debris Disk AU Microscopii}",
      journal = {\aj},
         year = 2023,
        month = oct,
       volume = {166},
       number = {4},
          eid = {150},
        pages = {150},
          doi = {10.3847/1538-3881/aced08},
archivePrefix = {arXiv},
       eprint = {2308.02486},
 primaryClass = {astro-ph.EP},
       adsurl = {https://ui.adsabs.harvard.edu/abs/2023AJ....166..150L}
}

@ARTICLE{Lawson2022,
       author = {{Lawson}, Kellen and {Currie}, Thayne and {Wisniewski}, John P. and {Groff}, Tyler D. and {McElwain}, Michael W. and {Schlieder}, Joshua E.},
        title = "{Constrained Reference Star Differential Imaging: Enabling High-fidelity Imagery of Highly Structured Circumstellar Disks}",
      journal = {\apjl},
         year = 2022,
        month = aug,
       volume = {935},
       number = {2},
          eid = {L25},
        pages = {L25},
          doi = {10.3847/2041-8213/ac853b},
archivePrefix = {arXiv},
       eprint = {2208.01606},
 primaryClass = {astro-ph.EP},
       adsurl = {https://ui.adsabs.harvard.edu/abs/2022ApJ...935L..25L}
}

@INPROCEEDINGS{Girard2022,
       author = {{Girard}, Julien H. and {Leisenring}, Jarron and {Kammerer}, Jens and {Gennaro}, Mario and {Rieke}, Marcia and {Stansberry}, John and {Rest}, Armin and {Egami}, Eiichi and {Sunnquist}, Ben and {Boyer}, Martha and {Canipe}, Alicia and {Correnti}, Matteo and {Hilbert}, Bryan and {Perrin}, Marshall D. and {Pueyo}, Laurent and {Soummer}, Remi and {Allen}, Marsha and {Bushouse}, Howard and {Aguilar}, Jonathan and {Brooks}, Brian and {Coe}, Dan and {DiFelice}, Audrey and {Golimowski}, David and {Hartig}, George and {Hines}, Dean C. and {Koekemoer}, Anton and {Nickson}, Bryony and {Nikolov}, Nikolay and {Kozhurina-Platais}, Vera and {Pirzkal}, Nor and {Robberto}, Massimo and {Sivaramakrishnan}, Anand and {Sohn}, Sangmo Tony and {Telfer}, Randal and {Wu}, Chi Rai and {Beatty}, Thomas and {Florian}, Michael and {Hainline}, Kevin and {Kelly}, Doug and {Misselt}, Karl and {Schlawin}, Everett and {Sun}, Fengwu and {Williams}, Christina and {Willmer}, Christopher and {Stark}, Christopher and {Ygouf}, Marie and {Carter}, Aarynn and {Beichman}, Charles and {Greene}, Thomas P. and {Roellig}, Thomas and {Krist}, John and {Adams Redai}, J{\'e}a. and {Wang}, Jason and {Clark}, Charles R. and {Lewis}, Dan and {Ferry}, Malcolm},
        title = "{JWST/NIRCam coronagraphy: commissioning and first on-sky results}",
    booktitle = {Space Telescopes and Instrumentation 2022: Optical, Infrared, and Millimeter Wave},
         year = 2022,
       editor = {{Coyle}, Laura E. and {Matsuura}, Shuji and {Perrin}, Marshall D.},
       series = {Society of Photo-Optical Instrumentation Engineers (SPIE) Conference Series},
       volume = {12180},
        month = aug,
          eid = {121803Q},
        pages = {121803Q},
          doi = {10.1117/12.2629636},
archivePrefix = {arXiv},
       eprint = {2208.00998},
 primaryClass = {astro-ph.IM},
       adsurl = {https://ui.adsabs.harvard.edu/abs/2022SPIE12180E..3QG}
}

@ARTICLE{Wagner2024,
       author = {{Wagner}, Kevin and {Leisenring}, Jarron and {Cugno}, Gabriele and {Mullin}, Camryn and {Dong}, Ruobing and {Wolff}, Schuyler G. and {Greene}, Thomas and {Johnstone}, Doug and {Meyer}, Michael R. and {Beichman}, Charles and {Boyer}, Martha and {Horner}, Scott and {Hodapp}, Klaus and {Kelly}, Doug and {McCarthy}, Don and {Roellig}, Tom and {Rieke}, George and {Rieke}, Marcia and {Sitko}, Michael and {Stansberry}, John and {Young}, Erick},
        title = "{JWST/NIRCam Imaging of Young Stellar Objects. I. Constraints on Planets Exterior to the Spiral Disk Around MWC 758}",
      journal = {\aj},
         year = 2024,
        month = apr,
       volume = {167},
       number = {4},
          eid = {181},
        pages = {181},
          doi = {10.3847/1538-3881/ad11d5},
archivePrefix = {arXiv},
       eprint = {2401.02830},
 primaryClass = {astro-ph.EP},
       adsurl = {https://ui.adsabs.harvard.edu/abs/2024AJ....167..181W}
}

@ARTICLE{Sanghi2022,
       author = {{Sanghi}, Aniket and {Zhou}, Yifan and {Bowler}, Brendan P.},
        title = "{Efficiently Imaging Accreting Protoplanets from Space: Reference Star Differential Imaging of the PDS 70 Planetary System Using the HST/WFC3 Archival PSF Library}",
      journal = {\aj},
         year = 2022,
        month = mar,
       volume = {163},
       number = {3},
          eid = {119},
        pages = {119},
          doi = {10.3847/1538-3881/ac477e},
archivePrefix = {arXiv},
       eprint = {2112.10777},
 primaryClass = {astro-ph.EP},
       adsurl = {https://ui.adsabs.harvard.edu/abs/2022AJ....163..119S}
}

@ARTICLE{Izquierdo2022,
       author = {{Izquierdo}, Andr{\'e}s F. and {Facchini}, Stefano and {Rosotti}, Giovanni P. and {van Dishoeck}, Ewine F. and {Testi}, Leonardo},
        title = "{A New Planet Candidate Detected in a Dust Gap of the Disk around HD 163296 through Localized Kinematic Signatures: An Observational Validation of the DISCMINER}",
      journal = {\apj},
         year = 2022,
        month = mar,
       volume = {928},
       number = {1},
          eid = {2},
        pages = {2},
          doi = {10.3847/1538-4357/ac474d},
archivePrefix = {arXiv},
       eprint = {2111.06367},
 primaryClass = {astro-ph.EP},
       adsurl = {https://ui.adsabs.harvard.edu/abs/2022ApJ...928....2I}
}

@ARTICLE{Izquierdo2023,
       author = {{Izquierdo}, A.~F. and {Testi}, L. and {Facchini}, S. and {Rosotti}, G.~P. and {van Dishoeck}, E.~F. and {W{\"o}lfer}, L. and {Paneque-Carre{\~n}o}, T.},
        title = "{The Disc Miner. II. Revealing gas substructures and kinematic signatures from planet-disc interaction through line profile analysis}",
      journal = {\aap},
         year = 2023,
        month = jun,
       volume = {674},
          eid = {A113},
        pages = {A113},
          doi = {10.1051/0004-6361/202245425},
archivePrefix = {arXiv},
       eprint = {2304.03607},
 primaryClass = {astro-ph.EP},
       adsurl = {https://ui.adsabs.harvard.edu/abs/2023A&A...674A.113I}
}

@ARTICLE{Dong2017,
       author = {{Dong}, Ruobing and {Fung}, Jeffrey},
        title = "{What is the Mass of a Gap-opening Planet?}",
      journal = {\apj},
         year = 2017,
        month = feb,
       volume = {835},
       number = {2},
          eid = {146},
        pages = {146},
          doi = {10.3847/1538-4357/835/2/146},
archivePrefix = {arXiv},
       eprint = {1612.04821},
 primaryClass = {astro-ph.EP},
       adsurl = {https://ui.adsabs.harvard.edu/abs/2017ApJ...835..146D}
}

@ARTICLE{Dong2015,
       author = {{Dong}, Ruobing and {Zhu}, Zhaohuan and {Rafikov}, Roman R. and {Stone}, James M.},
        title = "{Observational Signatures of Planets in Protoplanetary Disks: Spiral Arms Observed in Scattered Light Imaging Can be Induced by Planets}",
      journal = {\apjl},
         year = 2015,
        month = aug,
       volume = {809},
       number = {1},
          eid = {L5},
        pages = {L5},
          doi = {10.1088/2041-8205/809/1/L5},
archivePrefix = {arXiv},
       eprint = {1507.03596},
 primaryClass = {astro-ph.EP},
       adsurl = {https://ui.adsabs.harvard.edu/abs/2015ApJ...809L...5D}
}

@ARTICLE{Marley2007,
       author = {{Marley}, Mark S. and {Fortney}, Jonathan J. and {Hubickyj}, Olenka and {Bodenheimer}, Peter and {Lissauer}, Jack J.},
        title = "{On the Luminosity of Young Jupiters}",
      journal = {\apj},
         year = 2007,
        month = jan,
       volume = {655},
       number = {1},
        pages = {541-549},
          doi = {10.1086/509759},
archivePrefix = {arXiv},
       eprint = {astro-ph/0609739},
 primaryClass = {astro-ph},
       adsurl = {https://ui.adsabs.harvard.edu/abs/2007ApJ...655..541M}
}

@ARTICLE{Benisty2017,
       author = {{Benisty}, M. and {Stolker}, T. and {Pohl}, A. and {de Boer}, J. and {Lesur}, G. and {Dominik}, C. and {Dullemond}, C.~P. and {Langlois}, M. and {Min}, M. and {Wagner}, K. and {Henning}, T. and {Juhasz}, A. and {Pinilla}, P. and {Facchini}, S. and {Apai}, D. and {van Boekel}, R. and {Garufi}, A. and {Ginski}, C. and {M{\'e}nard}, F. and {Pinte}, C. and {Quanz}, S.~P. and {Zurlo}, A. and {Boccaletti}, A. and {Bonnefoy}, M. and {Beuzit}, J.~L. and {Chauvin}, G. and {Cudel}, M. and {Desidera}, S. and {Feldt}, M. and {Fontanive}, C. and {Gratton}, R. and {Kasper}, M. and {Lagrange}, A.-M. and {LeCoroller}, H. and {Mouillet}, D. and {Mesa}, D. and {Sissa}, E. and {Vigan}, A. and {Antichi}, J. and {Buey}, T. and {Fusco}, T. and {Gisler}, D. and {Llored}, M. and {Magnard}, Y. and {Moeller-Nilsson}, O. and {Pragt}, J. and {Roelfsema}, R. and {Sauvage}, J.-F. and {Wildi}, F.},
        title = "{Shadows and spirals in the protoplanetary disk HD 100453}",
      journal = {\aap},
         year = 2017,
        month = jan,
       volume = {597},
          eid = {A42},
        pages = {A42},
          doi = {10.1051/0004-6361/201629798},
archivePrefix = {arXiv},
       eprint = {1610.10089},
 primaryClass = {astro-ph.EP},
       adsurl = {https://ui.adsabs.harvard.edu/abs/2017A&A...597A..42B}
}

@ARTICLE{debes2017,
       author = {{Debes}, John H. and {Poteet}, Charles A. and {Jang-Condell}, Hannah and {Gaspar}, Andras and {Hines}, Dean and {Kastner}, Joel H. and {Pueyo}, Laurent and {Rapson}, Valerie and {Roberge}, Aki and {Schneider}, Glenn and {Weinberger}, Alycia J.},
        title = "{Chasing Shadows: Rotation of the Azimuthal Asymmetry in the TW Hya Disk}",
      journal = {\apj},
         year = 2017,
        month = feb,
       volume = {835},
       number = {2},
          eid = {205},
        pages = {205},
          doi = {10.3847/1538-4357/835/2/205},
archivePrefix = {arXiv},
       eprint = {1701.03152},
 primaryClass = {astro-ph.SR},
       adsurl = {https://ui.adsabs.harvard.edu/abs/2017ApJ...835..205D}
}

@ARTICLE{Marino2015,
       author = {{Marino}, S. and {Perez}, S. and {Casassus}, S.},
        title = "{Shadows Cast by a Warp in the HD 142527 Protoplanetary Disk}",
      journal = {\apjl},
         year = 2015,
        month = jan,
       volume = {798},
       number = {2},
          eid = {L44},
        pages = {L44},
          doi = {10.1088/2041-8205/798/2/L44},
archivePrefix = {arXiv},
       eprint = {1412.4632},
 primaryClass = {astro-ph.EP},
       adsurl = {https://ui.adsabs.harvard.edu/abs/2015ApJ...798L..44M}
}

@ARTICLE{Quiroz2022,
       author = {{Quiroz}, Juan and {Wallack}, Nicole L. and {Ren}, Bin and {Dong}, Ruobing and {Xuan}, Jerry W. and {Mawet}, Dimitri and {Millar-Blanchaer}, Maxwell A. and {Ruane}, Garreth},
        title = "{Improving Planet Detection with Disk Modeling: Keck/NIRC2 Imaging of the HD 34282 Single-armed Protoplanetary Disk}",
      journal = {\apjl},
         year = 2022,
        month = jan,
       volume = {924},
       number = {1},
          eid = {L4},
        pages = {L4},
          doi = {10.3847/2041-8213/ac3e62},
archivePrefix = {arXiv},
       eprint = {2111.12708},
 primaryClass = {astro-ph.EP},
       adsurl = {https://ui.adsabs.harvard.edu/abs/2022ApJ...924L...4Q}
}

@INPROCEEDINGS{Chrisiaens2024,
       author = {{Christiaens}, Valentin and {Samland}, Matthias and {Henning}, Thomas and {Portilla Revelo}, Bayron and {Perotti}, Giulia and {Matthews}, Elisabeth and {Absil}, Olivier and {Decin}, Leen and {Kamp}, Inga and {Boccaletti}, Anthony and {Tabone}, Benoit and {Marleau}, Gabriel-Dominique and {van Dishoeck}, Ewine F. and {G{\"u}del}, Manuel and {Lagage}, Pierre-Olivier and {Barrado}, David and {Caratti o Garatti}, Alessio and {Glauser}, Adrian M. and {Olofsson}, G{\"o}ran and {Ray}, Tom P. and {Scheithauer}, Silvia and {Vandenbussche}, Bart and {Waters}, L.~B.~F.~M. and {Arabhavi}, Aditya M. and {Grant}, Sierra L. and {Jang}, Hyerin and {Kanwar}, Jayatee and {Schreiber}, Juergen and {Schwarz}, Kamber and {Temmink}, Milou and {{\"O}stlin}, G{\"o}ran},
        title = "{JWST/NIRCam imaging of PDS 70 - A spiral accretion stream feeding PDS 70 c}",
    booktitle = {EAS2024, European Astronomical Society Annual Meeting},
         year = 2024,
        month = jul,
          eid = {1385},
        pages = {1385},
       adsurl = {https://ui.adsabs.harvard.edu/abs/2024eas..conf.1385C}
}

@ARTICLE{Ma2025,
       author = {{Ma}, J. and {Tazaki}, R. and {Schmid}, H.~M. and {Duch{\^e}ne}, G. and {Dominik}, C. and {Ginski}, C. and {M{\'e}nard}, F.},
        title = "{Multiwavelength analysis of polarized light in HD 100453}",
      journal = {\aap},
         year = 2025,
        month = oct,
       volume = {702},
          eid = {A78},
        pages = {A78},
          doi = {10.1051/0004-6361/202556172},
archivePrefix = {arXiv},
       eprint = {2510.15832},
 primaryClass = {astro-ph.EP},
       adsurl = {https://ui.adsabs.harvard.edu/abs/2025A&A...702A..78M}
}

@ARTICLE{Wang2020,
       author = {{Wang}, Jason J. and {Ginzburg}, Sivan and {Ren}, Bin and {Wallack}, Nicole and {Gao}, Peter and {Mawet}, Dimitri and {Bond}, Charlotte Z. and {Cetre}, Sylvain and {Wizinowich}, Peter and {De Rosa}, Robert J. and {Ruane}, Garreth and {Liu}, Michael C. and {Absil}, Olivier and {Alvarez}, Carlos and {Baranec}, Christoph and {Choquet}, {\'E}lodie and {Chun}, Mark and {Defr{\`e}re}, Denis and {Delorme}, Jacques-Robert and {Duch{\^e}ne}, Gaspard and {Forsberg}, Pontus and {Ghez}, Andrea and {Guyon}, Olivier and {Hall}, Donald N.~B. and {Huby}, Elsa and {Jolivet}, A{\"\i}ssa and {Jensen-Clem}, Rebecca and {Jovanovic}, Nemanja and {Karlsson}, Mikael and {Lilley}, Scott and {Matthews}, Keith and {M{\'e}nard}, Fran{\c{c}}ois and {Meshkat}, Tiffany and {Millar-Blanchaer}, Maxwell and {Ngo}, Henry and {Orban de Xivry}, Gilles and {Pinte}, Christophe and {Ragland}, Sam and {Serabyn}, Eugene and {Catal{\'a}n}, Ernesto Vargas and {Wang}, Ji and {Wetherell}, Ed and {Williams}, Jonathan P. and {Ygouf}, Marie and {Zuckerman}, Ben},
        title = "{Keck/NIRC2 L'-band Imaging of Jovian-mass Accreting Protoplanets around PDS 70}",
      journal = {\aj},
         year = 2020,
        month = jun,
       volume = {159},
       number = {6},
          eid = {263},
        pages = {263},
          doi = {10.3847/1538-3881/ab8aef},
archivePrefix = {arXiv},
       eprint = {2004.09597},
 primaryClass = {astro-ph.EP},
       adsurl = {https://ui.adsabs.harvard.edu/abs/2020AJ....159..263W}
}

@ARTICLE{Roumesy2026,
       author = {{Roumesy}, M. and {M{\'e}nard}, F. and {Duch{\^e}ne}, G. and {Tazaki}, R. and {Ginski}, C.},
        title = "{Probing dust properties through polarized scattered-light images of a sample of ring-shaped protoplanetary disks}",
      journal = {\aap},
         year = 2026,
        month = jun,
       volume = {710},
          eid = {A75},
        pages = {A75},
          doi = {10.1051/0004-6361/202659540},
archivePrefix = {arXiv},
       eprint = {2604.27657},
 primaryClass = {astro-ph.SR},
       adsurl = {https://ui.adsabs.harvard.edu/abs/2026A&A...710A..75R}
}

@ARTICLE{Fairlamb2015,
       author = {{Fairlamb}, J.~R. and {Oudmaijer}, R.~D. and {Mendigut{\'\i}a}, I. and {Ilee}, J.~D. and {van den Ancker}, M.~E.},
        title = "{A spectroscopic survey of Herbig Ae/Be stars with X-shooter - I. Stellar parameters and accretion rates}",
      journal = {\mnras},
         year = 2015,
        month = oct,
       volume = {453},
       number = {1},
        pages = {976-1001},
          doi = {10.1093/mnras/stv1576},
archivePrefix = {arXiv},
       eprint = {1507.05967},
 primaryClass = {astro-ph.SR},
       adsurl = {https://ui.adsabs.harvard.edu/abs/2015MNRAS.453..976F}
}

@ARTICLE{Gaia2023,
       author = {{Gaia Collaboration} and {Vallenari}, A. and {Brown}, A.~G.~A. and {Prusti}, T. and {de Bruijne}, J.~H.~J. and {Arenou}, F. and {Babusiaux}, C. and {Biermann}, M. and {Creevey}, O.~L. and {Ducourant}, C. and {Evans}, D.~W. and {Eyer}, L. and {Guerra}, R. and {Hutton}, A. and {Jordi}, C. and {Klioner}, S.~A. and {Lammers}, U.~L. and {Lindegren}, L. and {Luri}, X. and {Mignard}, F. and {Panem}, C. and {Pourbaix}, D. and {Randich}, S. and {Sartoretti}, P. and {Soubiran}, C. and {Tanga}, P. and {Walton}, N.~A. and {Bailer-Jones}, C.~A.~L. and {Bastian}, U. and {Drimmel}, R. and {Jansen}, F. and {Katz}, D. and {Lattanzi}, M.~G. and {van Leeuwen}, F. and {Bakker}, J. and {Cacciari}, C. and {Casta{\~n}eda}, J. and {De Angeli}, F. and {Fabricius}, C. and {Fouesneau}, M. and {Fr{\'e}mat}, Y. and {Galluccio}, L. and {Guerrier}, A. and {Heiter}, U. and {Masana}, E. and {Messineo}, R. and {Mowlavi}, N. and {Nicolas}, C. and {Nienartowicz}, K. and {Pailler}, F. and {Panuzzo}, P. and {Riclet}, F. and {Roux}, W. and {Seabroke}, G.~M. and {Sordo}, R. and {Th{\'e}venin}, F. and {Gracia-Abril}, G. and {Portell}, J. and {Teyssier}, D. and {Altmann}, M. and {Andrae}, R. and {Audard}, M. and {Bellas-Velidis}, I. and {Benson}, K. and {Berthier}, J. and {Blomme}, R. and {Burgess}, P.~W. and {Busonero}, D. and {Busso}, G. and {C{\'a}novas}, H. and {Carry}, B. and {Cellino}, A. and {Cheek}, N. and {Clementini}, G. and {Damerdji}, Y. and {Davidson}, M. and {de Teodoro}, P. and {Nu{\~n}ez Campos}, M. and {Delchambre}, L. and {Dell'Oro}, A. and {Esquej}, P. and {Fern{\'a}ndez-Hern{\'a}ndez}, J. and {Fraile}, E. and {Garabato}, D. and {Garc{\'\i}a-Lario}, P. and {Gosset}, E. and {Haigron}, R. and {Halbwachs}, J.-L. and {Hambly}, N.~C. and {Harrison}, D.~L. and {Hern{\'a}ndez}, J. and {Hestroffer}, D. and {Hodgkin}, S.~T. and {Holl}, B. and {Jan{\ss}en}, K. and {Jevardat de Fombelle}, G. and {Jordan}, S. and {Krone-Martins}, A. and {Lanzafame}, A.~C. and {L{\"o}ffler}, W. and {Marchal}, O. and {Marrese}, P.~M. and {Moitinho}, A. and {Muinonen}, K. and {Osborne}, P. and {Pancino}, E. and {Pauwels}, T. and {Recio-Blanco}, A. and {Reyl{\'e}}, C. and {Riello}, M. and {Rimoldini}, L. and {Roegiers}, T. and {Rybizki}, J. and {Sarro}, L.~M. and {Siopis}, C. and {Smith}, M. and {Sozzetti}, A. and {Utrilla}, E. and {van Leeuwen}, M. and {Abbas}, U. and {{\'A}brah{\'a}m}, P. and {Abreu Aramburu}, A. and {Aerts}, C. and {Aguado}, J.~J. and {Ajaj}, M. and {Aldea-Montero}, F. and {Altavilla}, G. and {{\'A}lvarez}, M.~A. and {Alves}, J. and {Anders}, F. and {Anderson}, R.~I. and {Anglada Varela}, E. and {Antoja}, T. and {Baines}, D. and {Baker}, S.~G. and {Balaguer-N{\'u}{\~n}ez}, L. and {Balbinot}, E. and {Balog}, Z. and {Barache}, C. and {Barbato}, D. and {Barros}, M. and {Barstow}, M.~A. and {Bartolom{\'e}}, S. and {Bassilana}, J.-L. and {Bauchet}, N. and {Becciani}, U. and {Bellazzini}, M. and {Berihuete}, A. and {Bernet}, M. and {Bertone}, S. and {Bianchi}, L. and {Binnenfeld}, A. and {Blanco-Cuaresma}, S. and {Blazere}, A. and {Boch}, T. and {Bombrun}, A. and {Bossini}, D. and {Bouquillon}, S. and {Bragaglia}, A. and {Bramante}, L. and {Breedt}, E. and {Bressan}, A. and {Brouillet}, N. and {Brugaletta}, E. and {Bucciarelli}, B. and {Burlacu}, A. and {Butkevich}, A.~G. and {Buzzi}, R. and {Caffau}, E. and {Cancelliere}, R. and {Cantat-Gaudin}, T. and {Carballo}, R. and {Carlucci}, T. and {Carnerero}, M.~I. and {Carrasco}, J.~M. and {Casamiquela}, L. and {Castellani}, M. and {Castro-Ginard}, A. and {Chaoul}, L. and {Charlot}, P. and {Chemin}, L. and {Chiaramida}, V. and {Chiavassa}, A. and {Chornay}, N. and {Comoretto}, G. and {Contursi}, G. and {Cooper}, W.~J. and {Cornez}, T. and {Cowell}, S. and {Crifo}, F. and {Cropper}, M. and {Crosta}, M. and {Crowley}, C. and {Dafonte}, C. and {Dapergolas}, A. and {David}, M. and {David}, P. and {de Laverny}, P. and {De Luise}, F. and {De March}, R.},
        title = "{Gaia Data Release 3. Summary of the content and survey properties}",
      journal = {\aap},
         year = 2023,
        month = jun,
       volume = {674},
          eid = {A1},
        pages = {A1},
          doi = {10.1051/0004-6361/202243940},
archivePrefix = {arXiv},
       eprint = {2208.00211},
 primaryClass = {astro-ph.GA},
       adsurl = {https://ui.adsabs.harvard.edu/abs/2023A&A...674A...1G}
}

@ARTICLE{Juillard2024,
       author = {{Juillard}, S. and {Christiaens}, V. and {Absil}, O. and {Stasevic}, S. and {Milli}, J.},
        title = "{Combining reference-star and angular differential imaging for high-contrast imaging of extended sources}",
      journal = {\aap},
         year = 2024,
        month = aug,
       volume = {688},
          eid = {A185},
        pages = {A185},
          doi = {10.1051/0004-6361/202449747},
archivePrefix = {arXiv},
       eprint = {2406.14444},
 primaryClass = {astro-ph.EP},
       adsurl = {https://ui.adsabs.harvard.edu/abs/2024A&A...688A.185J}
}

@ARTICLE{asensio-torres2021,
       author = {{Asensio-Torres}, R. and {Henning}, Th. and {Cantalloube}, F. and {Pinilla}, P. and {Mesa}, D. and {Garufi}, A. and {Jorquera}, S. and {Gratton}, R. and {Chauvin}, G. and {Szul{\'a}gyi}, J. and {van Boekel}, R. and {Dong}, R. and {Marleau}, G.-D. and {Benisty}, M. and {Villenave}, M. and {Bergez-Casalou}, C. and {Desgrange}, C. and {Janson}, M. and {Keppler}, M. and {Langlois}, M. and {M{\'e}nard}, F. and {Rickman}, E. and {Stolker}, T. and {Feldt}, M. and {Fusco}, T. and {Gluck}, L. and {Pavlov}, A. and {Ramos}, J.},
        title = "{Perturbers: SPHERE detection limits to planetary-mass companions in protoplanetary disks}",
      journal = {\aap},
         year = 2021,
        month = aug,
       volume = {652},
          eid = {A101},
        pages = {A101},
          doi = {10.1051/0004-6361/202140325},
archivePrefix = {arXiv},
       eprint = {2103.05377},
 primaryClass = {astro-ph.EP},
       adsurl = {https://ui.adsabs.harvard.edu/abs/2021A&A...652A.101A}
}

@ARTICLE{Cugno2023ISPY,
       author = {{Cugno}, G. and {Pearce}, T.~D. and {Launhardt}, R. and {Bonse}, M.~J. and {Ma}, J. and {Henning}, T. and {Quirrenbach}, A. and {S{\'e}gransan}, D. and {Matthews}, E.~C. and {Quanz}, S.~P. and {Kennedy}, G.~M. and {M{\"u}ller}, A. and {Reffert}, S. and {Rickman}, E.~L.},
        title = "{ISPY: NACO Imaging Survey for Planets around Young stars. The demographics of forming planets embedded in protoplanetary disks}",
      journal = {\aap},
         year = 2023,
        month = jan,
       volume = {669},
          eid = {A145},
        pages = {A145},
          doi = {10.1051/0004-6361/202244891},
archivePrefix = {arXiv},
       eprint = {2211.15434},
 primaryClass = {astro-ph.EP},
       adsurl = {https://ui.adsabs.harvard.edu/abs/2023A&A...669A.145C}
}

@ARTICLE{Ren2023,
       author = {{Ren}, Bin B. and {Benisty}, Myriam and {Ginski}, Christian and {Tazaki}, Ryo and {Wallack}, Nicole L. and {Milli}, Julien and {Garufi}, Antonio and {Bae}, Jaehan and {Facchini}, Stefano and {M{\'e}nard}, Fran{\c{c}}ois and {Pinilla}, Paola and {Swastik}, C. and {Teague}, Richard and {Wahhaj}, Zahed},
        title = "{Protoplanetary disks in K$_{s}$-band total intensity and polarized light}",
      journal = {\aap},
         year = 2023,
        month = dec,
       volume = {680},
          eid = {A114},
        pages = {A114},
          doi = {10.1051/0004-6361/202347353},
archivePrefix = {arXiv},
       eprint = {2310.08589},
 primaryClass = {astro-ph.EP},
       adsurl = {https://ui.adsabs.harvard.edu/abs/2023A&A...680A.114R}
}

@article{Arun2019,
    author  = {Arun, R. and Mathew, B. and Manoj, P. and
               Ujjwal, K. and Kartha, S. S. and
               Viswanath, G. and Narang, M. and Paul, K. T.},
    title   = {On the Mass Accretion Rate and Infrared Excess
               in Herbig Ae/Be Stars},
    journal = {The Astronomical Journal},
    year    = {2019},
    volume  = {157},
    number  = {4},
    pages   = {159},
    doi     = {10.3847/1538-3881/ab0ca1}
}

@ARTICLE{Tazaki2019,
       author = {{Tazaki}, Ryo and {Tanaka}, H. and {Muto}, T. and {Kataoka}, A. and {Okuzumi}, S.},
        title = "{Effect of dust size and structure on scattered-light images of protoplanetary discs}",
      journal = {\mnras},
         year = 2019,
        month = jun,
       volume = {485},
       number = {4},
        pages = {4951-4966},
          doi = {10.1093/mnras/stz662},
archivePrefix = {arXiv},
       eprint = {1903.01890},
 primaryClass = {astro-ph.EP},
       adsurl = {https://ui.adsabs.harvard.edu/abs/2019MNRAS.485.4951T}
}

@ARTICLE{Ginski2023,
       author = {{Ginski}, Christian and {Tazaki}, Ryo and {Dominik}, Carsten and {Stolker}, Tomas},
        title = "{Observed Polarized Scattered Light Phase Functions of Planet-forming Disks}",
      journal = {\apj},
         year = 2023,
        month = aug,
       volume = {953},
       number = {1},
          eid = {92},
        pages = {92},
          doi = {10.3847/1538-4357/acdc97},
archivePrefix = {arXiv},
       eprint = {2301.04617},
 primaryClass = {astro-ph.EP},
       adsurl = {https://ui.adsabs.harvard.edu/abs/2023ApJ...953...92G}
}

@ARTICLE{Stolker2016,
       author = {{Stolker}, T. and {Dominik}, C. and {Min}, M. and {Garufi}, A. and {Mulders}, G.~D. and {Avenhaus}, H.},
        title = "{Scattered light mapping of protoplanetary disks}",
      journal = {\aap},
         year = 2016,
        month = dec,
       volume = {596},
          eid = {A70},
        pages = {A70},
          doi = {10.1051/0004-6361/201629098},
archivePrefix = {arXiv},
       eprint = {1609.09505},
 primaryClass = {astro-ph.EP},
       adsurl = {https://ui.adsabs.harvard.edu/abs/2016A&A...596A..70S}
}

@ARTICLE{Bonse2023,
       author = {{Bonse}, Markus J. and {Garvin}, Emily O. and {Gebhard}, Timothy D. and {Dannert}, Felix A. and {Cantalloube}, Faustine and {Cugno}, Gabriele and {Absil}, Olivier and {Hayoz}, Jean and {Milli}, Julien and {Kasper}, Markus and {Quanz}, Sascha P.},
        title = "{Comparing Apples with Apples: Robust Detection Limits for Exoplanet High-contrast Imaging in the Presence of Non-Gaussian Noise}",
      journal = {\aj},
         year = 2023,
        month = aug,
       volume = {166},
       number = {2},
          eid = {71},
        pages = {71},
          doi = {10.3847/1538-3881/acc93c},
archivePrefix = {arXiv},
       eprint = {2303.12030},
 primaryClass = {astro-ph.EP},
       adsurl = {https://ui.adsabs.harvard.edu/abs/2023AJ....166...71B}
}

@ARTICLE{Lin2026,
       author = {{Lin}, Yu-Chia and {Leisenring}, Jarron and {Wolff}, Schuyler G. and {Hom}, Justin and {Lawson}, Kellen and {Douglas}, Ewan S. and {Rieke}, George and {Cugno}, Gabriele and {Debes}, John and {Dong}, Ruobing and et al.},
        title = "{JWST/NIRCam Imaging of Young Stellar Objects. IV. Detailed Imaging of the Protoplanetary Disk around TW Hya}",
      journal = {\aj},
         year = 2026,
        month = sep,
       volume = {172},
       number = {3},
          eid = {179},
        pages = {179},
          doi = {10.3847/1538-3881/ae90a6},
archivePrefix = {arXiv},
       eprint = {2607.23992},
 primaryClass = {astro-ph.EP},
       adsurl = {https://scixplorer.org/abs/2026AJ....172..179L}
}

@ARTICLE{Zhou2025,
       author = {{Zhou}, Yifan and {Bowler}, Brendan P. and {Sanghi}, Aniket and {Marleau}, Gabriel-Dominique and {Takasao}, Shinsuke and {Aoyama}, Yuhiko and {Hasegawa}, Yasuhiro and {Thanathibodee}, Thanawuth and {Uyama}, Taichi and {Hashimoto}, Jun and {Wagner}, Kevin and {Calvet}, Nuria and {Demars}, Dorian and {Wu}, Ya-Lin and {Biddle}, Lauren I. and {Haffert}, Sebastiaan Y. and {Bryan}, Marta L.},
        title = "{Evidence for Variable Accretion onto PDS 70 c and Implications for Protoplanet Detections}",
      journal = {\apjl},
         year = 2025,
        month = feb,
       volume = {980},
       number = {2},
          eid = {L39},
        pages = {L39},
          doi = {10.3847/2041-8213/adb134},
archivePrefix = {arXiv},
       eprint = {2502.14024},
 primaryClass = {astro-ph.EP},
       adsurl = {https://ui.adsabs.harvard.edu/abs/2025ApJ...980L..39Z}
}

@ARTICLE{Close2025,
       author = {{Close}, Laird M. and {Males}, Jared R. and {Li}, Jialin and {Haffert}, Sebastiaan Y. and {Long}, Joseph D. and {Hedglen}, Alexander D. and {Weinberger}, Alycia J. and {Follette}, Katherine B. and {Apai}, Daniel and {Doyon}, Rene and {Foster}, Warren and {Gasho}, Victor and {Van Gorkom}, Kyle and {Guyon}, Olivier and {Kautz}, Maggie Y. and {Kueny}, Jay and {Lumbres}, Jennifer and {McLeod}, Avalon and {McEwen}, Eden and {Pavao}, Clarissa and {Pearce}, Logan and {Perez}, Laura and {Schatz}, Lauren and {Szul{\'a}gyi}, Judit and {Wagner}, Kevin and {Wu}, Ya-Lin},
        title = "{Three Years of High-contrast Imaging of the PDS 70 b and c Exoplanets at H{\ensuremath{\alpha}} with MagAO-X: Evidence of Strong Protoplanet H{\ensuremath{\alpha}} Variability and Circumplanetary Dust}",
      journal = {\aj},
         year = 2025,
        month = jan,
       volume = {169},
       number = {1},
          eid = {35},
        pages = {35},
          doi = {10.3847/1538-3881/ad8648},
archivePrefix = {arXiv},
       eprint = {2502.14038},
 primaryClass = {astro-ph.EP},
       adsurl = {https://ui.adsabs.harvard.edu/abs/2025AJ....169...35C}
}

@ARTICLE{Hammond2022,
       author = {{Hammond}, Iain and {Christiaens}, Valentin and {Price}, Daniel J. and {Ubeira-Gabellini}, Maria Giulia and {Baird}, Jennifer and {Calcino}, Josh and {Benisty}, Myriam and {Lodato}, Giuseppe and {Testi}, Leonardo and {Pinte}, Christophe and {Toci}, Claudia and {Fedele}, Davide},
        title = "{External or internal companion exciting the spiral arms in CQ Tau?}",
      journal = {\mnras},
         year = 2022,
        month = oct,
       volume = {515},
       number = {4},
        pages = {6109-6121},
          doi = {10.1093/mnras/stac2119},
archivePrefix = {arXiv},
       eprint = {2207.08587},
 primaryClass = {astro-ph.EP},
       adsurl = {https://ui.adsabs.harvard.edu/abs/2022MNRAS.515.6109H}
}

@ARTICLE{Cugno2024,
       author = {{Cugno}, Gabriele and {Leisenring}, Jarron and {Wagner}, Kevin R. and {Mullin}, Camryn and {Dong}, Ruobing and {Greene}, Thomas and {Johnstone}, Doug and {Meyer}, Michael R. and {Wolff}, Schuyler G. and {Beichman}, Charles and {Boyer}, Martha and {Horner}, Scott and {Hodapp}, Klaus and {Kelly}, Doug and {McCarthy}, Don and {Roellig}, Thomas and {Rieke}, George and {Rieke}, Marcia and {Stansberry}, John and {Young}, Erick},
        title = "{JWST/NIRCam Imaging of Young Stellar Objects. II. Deep Constraints on Giant Planets and a Planet Candidate Outside of the Spiral Disk Around SAO 206462}",
      journal = {\aj},
         year = 2024,
        month = apr,
       volume = {167},
       number = {4},
          eid = {182},
        pages = {182},
          doi = {10.3847/1538-3881/ad1ffc},
archivePrefix = {arXiv},
       eprint = {2401.02834},
 primaryClass = {astro-ph.EP},
       adsurl = {https://ui.adsabs.harvard.edu/abs/2024AJ....167..182C}
}

@ARTICLE{Gomez2017,
       author = {{Gomez Gonzalez}, Carlos Alberto and {Wertz}, Olivier and {Absil}, Olivier and {Christiaens}, Valentin and {Defr{\`e}re}, Denis and {Mawet}, Dimitri and {Milli}, Julien and {Absil}, Pierre-Antoine and {Van Droogenbroeck}, Marc and {Cantalloube}, Faustine and {Hinz}, Philip M. and {Skemer}, Andrew J. and {Karlsson}, Mikael and {Surdej}, Jean},
        title = "{VIP: Vortex Image Processing Package for High-contrast Direct Imaging}",
      journal = {\aj},
         year = 2017,
        month = jul,
       volume = {154},
       number = {1},
          eid = {7},
        pages = {7},
          doi = {10.3847/1538-3881/aa73d7},
archivePrefix = {arXiv},
       eprint = {1705.06184},
 primaryClass = {astro-ph.IM},
       adsurl = {https://ui.adsabs.harvard.edu/abs/2017AJ....154....7G}
}

@ARTICLE{Robertson2026,
       author = {{Robertson}, Brant E. and {Johnson}, Benjamin D. and {Tacchella}, Sandro and {Eisenstein}, Daniel J. and {Hainline}, Kevin and {Alberts}, Stacey and {Arribas}, Santiago and {Baker}, William M. and {Bunker}, Andrew J. and {Cameron}, Alex J. and {Carniani}, Stefano and {Carreira}, Courtney and {Chevallard}, Jacopo and {Circosta}, Chiara and {Curtis-Lake}, Emma and {Danhaive}, A. Lola and {Duan}, Qiao and {Egami}, Eiichi and {Hausen}, Ryan and {Helton}, Jakob M. and {Ji}, Zhiyuan and {Maiolino}, Roberto and {P{\'e}rez-Gonz{\'a}lez}, Pablo G. and {Pusk{\'a}s}, D{\'a}vid and {Rieke}, Marcia and {Rinaldi}, Pierluigi and {Sun}, Fengwu and {Sun}, Yang and {{\"U}bler}, Hannah and {Trussler}, James A.~A. and {Villanueva}, Natalia C. and {Whitler}, Lily and {Williams}, Christina C. and {Willmer}, Christopher N.~A. and {Willott}, Chris and {Wu}, Zihao and {Zhu}, Yongda},
        title = "{JWST Advanced Deep Extragalactic Survey (JADES) Data Release 5: Photometric Catalog}",
      journal = {arXiv e-prints},
         year = 2026,
        month = jan,
          eid = {arXiv:2601.15956},
        pages = {arXiv:2601.15956},
          doi = {10.48550/arXiv.2601.15956},
archivePrefix = {arXiv},
       eprint = {2601.15956},
 primaryClass = {astro-ph.GA},
       adsurl = {https://ui.adsabs.harvard.edu/abs/2026arXiv260115956R}
}

@INPROCEEDINGS{Krist2009,
       author = {{Krist}, John E. and {Balasubramanian}, Kunjithapatham and {Beichman}, Charles A. and {Echternach}, Pierre M. and {Green}, Joseph J. and {Liewer}, Kurt M. and {Muller}, Richard E. and {Serabyn}, Eugene and {Shaklan}, Stuart B. and {Trauger}, John T. and {Wilson}, Daniel W. and {Horner}, Scott D. and {Mao}, Yalan and {Somerstein}, Stephen F. and {Vasudevan}, Gopal and {Kelly}, Douglas M. and {Rieke}, Marcia J.},
        title = "{The JWST/NIRCam coronagraph: mask design and fabrication}",
    booktitle = {Techniques and Instrumentation for Detection of Exoplanets IV},
         year = 2009,
       editor = {{Shaklan}, Stuart B.},
       series = {Society of Photo-Optical Instrumentation Engineers (SPIE) Conference Series},
       volume = {7440},
        month = aug,
          eid = {74400W},
        pages = {74400W},
          doi = {10.1117/12.826448},
       adsurl = {https://ui.adsabs.harvard.edu/abs/2009SPIE.7440E..0WK}
}

@ARTICLE{Bensity2026,
       author = {{Benisty}, Myriam and {Facchini}, Stefano and {Teague}, Richard and {Zagaria}, Francesco and {Curone}, Pietro and {Pezzotta}, Viviana and {Bae}, Jaehan and {Cugno}, Gabriele and {Price}, Daniel J.},
        title = "{Mapping the WISPIT 2 Planet-hosting Cavity at Sub-Hill-radius Scales}",
      journal = {\apjl},
         year = 2026,
        month = oct,
       volume = {1009},
       number = {2},
          eid = {L32},
        pages = {L32},
          doi = {10.3847/2041-8213/aea214},
archivePrefix = {arXiv},
       eprint = {2609.04946},
 primaryClass = {astro-ph.EP},
       adsurl = {https://ui.adsabs.harvard.edu/abs/2026ApJ..1009L..32B}
}

@ARTICLE{vandermarel2026,
       author = {{van der Marel}, Nienke and {Stadler}, Jochen and {Izquierdo}, Andres F. and {Dong}, Ruobing and {Bitsch}, Bertram and {Byrne}, Jake and {van Capelleveen}, Richelle and {Lawlor}, Chloe and {Ginski}, Christian and {Kenworthy}, Matthew and {.}},
        title = "{Planetary gas gaps and kinematic signatures in the planet forming disk around WISPIT 2}",
      journal = {arXiv e-prints},
         year = 2026,
        month = sep,
          eid = {arXiv:2609.05230},
        pages = {arXiv:2609.05230},
          doi = {10.48550/arXiv.2609.05230},
archivePrefix = {arXiv},
       eprint = {2609.05230},
 primaryClass = {astro-ph.EP},
       adsurl = {https://ui.adsabs.harvard.edu/abs/2026arXiv260905230V}
}

@ARTICLE{Ruzza2025,
       author = {{Ruzza}, A. and {Lodato}, G. and {Rosotti}, G.~P. and {Armitage}, P.~J.},
        title = "{DBNets2.0: Simulation-based inference for planet-induced dust substructures in protoplanetary discs}",
      journal = {\aap},
         year = 2025,
        month = aug,
       volume = {700},
          eid = {A190},
        pages = {A190},
          doi = {10.1051/0004-6361/202554401},
archivePrefix = {arXiv},
       eprint = {2506.11200},
 primaryClass = {astro-ph.EP},
       adsurl = {https://ui.adsabs.harvard.edu/abs/2025A&A...700A.190R}
}

@ARTICLE{Zhu2019,
       author = {{Zhu}, Zhaohuan},
        title = "{Inclined massive planets in a protoplanetary disc: gap opening, disc breaking, and observational signatures}",
      journal = {\mnras},
         year = 2019,
        month = mar,
       volume = {483},
       number = {3},
        pages = {4221-4241},
          doi = {10.1093/mnras/sty3358},
archivePrefix = {arXiv},
       eprint = {1812.01262},
 primaryClass = {astro-ph.EP},
       adsurl = {https://ui.adsabs.harvard.edu/abs/2019MNRAS.483.4221Z}
}
\bibliographystyle{aasjournalv7}



\end{document}